\documentclass[aps,prd,reprint,floatfix,superscriptaddress,preprintnumbers]{revtex4-2}

\usepackage{graphicx,color,dcolumn,booktabs,bm}
\usepackage{amsmath}
\usepackage{graphicx}
\usepackage{longtable}
\usepackage{txfonts}
\usepackage{overpic}
\usepackage{amssymb}
\usepackage{capt-of}
\usepackage{float}
\usepackage{float}
\usepackage{graphicx}
\usepackage{array}
\usepackage{amssymb}
\usepackage{soul}
\usepackage{xcolor}
\usepackage{epsfig}
\usepackage{amssymb}
\usepackage{rotating}
\usepackage{epstopdf}
\usepackage{appendix}
\usepackage{indentfirst}
\usepackage{feynmf}   
\usepackage{slashed}  
\usepackage{cases}
\usepackage{color}
\usepackage{multirow}
\usepackage{graphicx,color,dcolumn,booktabs,bm}
\usepackage{cases}
\usepackage{array}
\usepackage{xcolor}
\usepackage{graphicx}
\usepackage[markup=underlined]{changes}
\usepackage{booktabs}
\usepackage{epstopdf}
\usepackage{bm}
\usepackage{amsmath}
\usepackage{amsfonts}
\usepackage{amssymb}
\usepackage{color}
\usepackage{multirow}
\usepackage{footnote}

\makeatletter
\renewcommand{\@caption@fignum@sep}{:\ }
\makeatother

\usepackage[colorlinks, citecolor=blue,anchorcolor=red,menucolor=red,linkcolor=blue,filecolor=red,runcolor=red,urlcolor=blue,frenchlinks=red,pdfcreator=RevTeX4-2, pdfproducer=XeLaTeX]{hyperref}

\begin{document}
\preprint{arXiv: 2612.28104}
\title{Near-threshold molecular pentaquark candidates in the $\Xi_b^{(\prime,*)}\bar{B}^{(*)}$ and $\Xi_b^{(\prime,*)}B^{(*)}$ systems
}

\author{Guang-Hui Luo}
\email[]{lghhenu@henu.edu.cn} 
\affiliation{School of Physics and Electronics, Henan University, Kaifeng 475004, China}

\author{Xin-Hui Zhang}
\email[]{19819064008@henu.edu.cn} 
\affiliation{School of Physics and Electronics, Henan University, Kaifeng 475004, China}


\author{Jingya Zhu}
\email[Corresponding author:]{zhujy@henu.edu.cn} 
\affiliation{School of Physics and Electronics, Henan University, Kaifeng 475004, China}

\begin{abstract}
We investigate near-threshold molecular pentaquark candidates in the hidden-bottom strange $\Xi_b^{(\ast,\prime)}B^{(\ast)}$ and double-bottom strange $\Xi_b^{(\ast,\prime)}\bar{B}^{(\ast)}$ systems using the one-boson-exchange model. 
We combine the Gaussian expansion and complex scaling methods to solve the coupled-channel Schr\"odinger equation with $S$--$D$ wave mixing for $J^P=1/2^-$ and $3/2^-$. 
Separate single-channel $S$-wave calculations are performed for $J^P=5/2^-$.
Over the cutoff range $\Lambda=800\text{--}1100~\mathrm{MeV}$, the hidden-bottom sector yields one bound-state branch and two resonance branches in the $I(J^P)=0(1/2^-)$ channel, and one bound-state branch and one resonance branch in the $0(3/2^-)$ channel. 
Two narrow resonance branches are found in the $1(3/2^-)$ channel, whereas no candidate pole is obtained in the $1(1/2^-)$ channel. 
In the double-bottom sector, bound-state branches occur in the $I(J^P)=0(1/2^-)$, $1(1/2^-)$, and $1(3/2^-)$ channels, while two resonance branches are obtained in each of the $0(3/2^-)$ and $1(3/2^-)$ channels.
Both systems support isoscalar $J^P=5/2^-$ bound states within the $S$-wave approximation, and an additional isovector bound state is found in the double-bottom system.
Throughout, bound-state assignments refer to the lowest threshold retained for the specified quantum numbers. 
We identify resonances as isolated complex eigenvalues that remain separated from the rotated continua and approximately stationary as the complex scaling angle varies. 
We assess a molecular interpretation from the pole's proximity to threshold, cutoff dependence, width, spatial extent, and channel composition. 
Spatially extended shallow bound states are favored as loosely bound molecular candidates, while compact solutions and states requiring larger cutoffs warrant greater caution. 
These model-dependent predictions provide targets for experimental searches for hidden-bottom and double-bottom strange pentaquarks. 

\end{abstract}

\maketitle

\setlength{\abovedisplayskip}{6pt plus 2pt minus 2pt}
\setlength{\belowdisplayskip}{6pt plus 2pt minus 2pt}
\setlength{\abovedisplayshortskip}{3pt plus 1pt minus 1pt}
\setlength{\belowdisplayshortskip}{3pt plus 1pt minus 1pt}
\setlength{\jot}{2pt}

\section{Introduction}
    
Over the past two decades, experiments at high-energy hadron colliders and related facilities have identified a series of exotic hadron candidates, prompting extensive theoretical work on their structure \cite{Guo:2017jvc,Brambilla:2019esw,Chen:2022asf,Johnson:2024omq,Liu:2024uxn,Bicudo:2022cqi,Wang:2025sic,Husken:2024rdk,Ahn:2025ebm,Praszalowicz:2024mji,Kim:2024tae,Liu:2019zoy,Ali:2017jda,Esposito:2016noz,Chen:2016qju,Richard:2016eis,Lebed:2016hpi,Yang:2020atz}. 
The nature of these states has been discussed in terms of several possible configurations, including hadronic molecules, compact multiquark configurations, hybrids, and glueballs \cite{Dorfan:1965zz,Zweig:1964ruk,Cheng:2015vpn,Meng:2022ozq,Jia:2023upb,Zou:2026ngp,Dai:2026fkg,Yamaguchi:2019vea,Dong:2021juy,Dong:2021bvy,Yin:2026zbj,Zhang:2026kbq,Su:2025toa,Wang:2026vrx}.
Exotic hadron spectroscopy has therefore become a central topic in hadron physics. 

Following its first report of hidden-charm pentaquark candidates \cite{LHCb:2015yax}, the LHCb Collaboration identified the $P_c(4312)$, $P_c(4440)$, and $P_c(4457)$ structures in the $J/\psi p$ invariant mass spectrum \cite{LHCb:2019kea}. 
In the strange sector, LHCb reported evidence for $P_{cs}(4459)$ \cite{Aaij:2020gdg} and subsequently observed the $P_{cs}(4338)$ structure in the $J/\psi \Lambda$ channel \cite{LHCb:2022ogu}. 
Candidates that can be described as systems of two or more color-singlet hadrons are particularly relevant, since their internal structures differ from those of conventional compact hadrons. 
Many of them lie close to the corresponding two-body hadron thresholds, a feature suggestive of a hadronic molecular interpretation \cite{Tornqvist:1991ks,Weinberg:1965zz,Tornqvist:1993ng}.
Identifying molecular candidates among the observed structures and predicting related states could guide future experimental searches.

In this context, the $P_{cs}(4338)$ and $P_{cs}(4459)$ states have often been interpreted as near-threshold $\Xi_c \bar{D}$ and $\Xi_c \bar{D}^*$ hadronic molecules, respectively \cite{Xiao:2019gjd,Chen:2021spf,Peng:2020hql,Du:2021bgb,Yan:2022wuz,Nakamura:2022jpd,Wang:2019nwt,Lu:2021irg}.
In 2025, the Belle and Belle II Collaborations reported evidence for $P_{c\bar c s}(4459)^0$ in inclusive $\Upsilon(1S,2S)$ decays using data collected by Belle~\cite{Belle:2025pey}. 
The nominal fit used Gaussian constraints from the LHCb mass and width measurements. 
A fit without these constraints yielded a mass and a width consistent with the LHCb values. 

In contrast, no unambiguous direct signal has been observed for hidden-bottom strange pentaquarks ($P_{bs}$), and most studies rely on phenomenological models. 
Following the strategy used for the $P_c$ and $P_{cs}$ states, we ask whether hidden-bottom pentaquark states with strangeness exist. 
This question can be addressed by starting from the observed hidden-charm strange pentaquark candidates and extending the relevant dynamics to the bottom sector through heavy-quark symmetry \cite{Isgur:1989vq,Isgur:1991wq,Neubert:1993mb,Casalbuoni:1996pg}.
Heavy-quark spin and flavor symmetries imply that the light degrees of freedom largely determine the low-energy interactions of heavy hadrons.
Charm and bottom systems may therefore exhibit similar dynamics \cite{Isgur:1989vq,Isgur:1991wq,Neubert:1993mb,Casalbuoni:1996pg,Meng:2022ozq}.
Previous studies have suggested that the interactions between bottom hadrons can be viewed as heavy-flavor extensions of those between their charm counterparts, leading to predictions of a series of bottom-sector hadronic molecular candidates \cite{Peng:2019wys,Wang:2019ato,Zhu:2020vto,Mutuk:2024ltc,Song:2024yli,Song:2025yut,Shen:2022csj,Lin:2023owt,Wang:2026fiveflavor}.

Although the $\Xi_b^{(\ast,\prime)} \bar{B}^{(\ast)}$ and $\Xi_b^{(\ast,\prime)} B^{(\ast)}$ systems have not yet been observed experimentally, they remain of theoretical interest in heavy-flavor hadron spectroscopy \cite{Mutuk:2024ltc,Song:2025yut,Lin:2023iww,Zheng:2026kpj}.
In the former systems, the baryon and the antimeson each contain a bottom quark, placing these systems in the double-bottom sector. 
The latter contain a $\bar{b}b$ pair and belong to the hidden-bottom strange pentaquark sector \cite{Peng:2019wys,Wang:2019ato,Zhu:2020vto,Mutuk:2024ltc}. 
The two classes have similar light-flavor structures but differ in their heavy-quark content. 
Motivated by these considerations, we systematically study both the $\Xi_b^{(\ast,\prime)} \bar{B}^{(\ast)}$ and $\Xi_b^{(\ast,\prime)} B^{(\ast)}$ systems, aiming to identify channels that may yield observable signals in future experiments. 
This study may provide theoretical guidance for experimental searches for the corresponding molecular pentaquark states and a basis for further analyses of their spectra and spatial structures. 

We employ the one-boson-exchange (OBE) model \cite{Tornqvist:1991ks,Meng:2022ozq,Liu:2019zvb,Wang:2019ato,Wu:2023uva,Tornqvist:1993vu,Machleidt:2000ge} to describe the effective interactions in the $\Xi_b^{(\ast,\prime)} \bar{B}^{(\ast)}$ and $\Xi_b^{(\ast,\prime)} B^{(\ast)}$ systems, including $S$--$D$ wave mixing and coupled-channel effects \cite{Chen:2020kco,Wang:2019ato,Zhu:2020vto}.
The coupled-channel Schrödinger equation is then solved using the complex scaling method (CSM) together with the Gaussian expansion method (GEM) \cite{Hiyama:2018ivm,Hiyama:2003cu,Yu:2021lmb,Shimizu:2017xrg}.
These methods have been widely applied and tested in weakly bound two-hadron systems, including the deuteron \cite{Machleidt:1987hj,Ding:2009vj,Lee:2011rka,Liu:2017mrh,Aoyama:2006hrz}.

The paper is organized as follows.
Section~\ref{sec:formalism} presents the OBE interactions and the GEM--CSM framework. 
Section~\ref{sec:results} reports the coupled-channel results for the hidden-bottom strange $\Xi_b^{(\ast,\prime)}B^{(\ast)}$ and double-bottom strange $\Xi_b^{(\ast,\prime)}\bar{B}^{(\ast)}$ systems, as well as the single-channel $S$-wave results for $J^P=5/2^-$. 
Section~\ref{sec:summary} summarizes the candidate states and discusses their possible decay modes. 
The explicit spin structures and coordinate-space potentials are collected in the Appendix.

\section{Theoretical Framework and Computational Methods}\label{sec:formalism}
\subsection{Complex Scaling and Gaussian Expansion Methods}
Our calculation combines one-boson-exchange (OBE) interactions, basis discretization using the Gaussian expansion method (GEM), and pole identification using the complex scaling method (CSM). 
The OBE model gives the coupled-channel potential matrix. 
Using GEM, we expand the radial wave function in each channel in a finite Gaussian basis. 
In the CSM, we rotate the continuum spectrum into the complex energy plane using a real scaling angle $\theta$ and solve $H_\theta \Psi_\theta = E\Psi_\theta$. 
In the retained channel space, a bound state corresponds to a discrete real eigenvalue below the lowest threshold for the specified quantum numbers. 
A resonance appears as an isolated complex eigenvalue that remains approximately stationary as the discretized continuum rotates about its channel thresholds.
The complex resonance energy is written as $E = E_r - i\Gamma/2$, where $E_r$ and $\Gamma$ are the pole mass and pole width, respectively.
This formulation allows bound states and resonances to be treated within the same eigenvalue framework~\cite{Aguilar:1971ve,Balslev:1971vb,Moiseyev:1998kg}.

For a positive real scaling angle $\theta$, the complex scaling operator $U(\theta)$ acts on the relative coordinate $\bm{r}$ and its conjugate momentum $\bm{p}$ as follows.
\begin{equation}
\bm{r}^{\prime} = U(\theta)\bm{r}U^{-1}(\theta) = \bm{r} e^{i\theta},
\qquad
\bm{p}^{\prime} = U(\theta)\bm{p}U^{-1}(\theta) = \bm{p} e^{-i\theta}.
\end{equation}
This operator satisfies $U(\theta) U^{-1}(\theta) =1$.
The corresponding similarity transformation gives the Schrödinger equation in the form
\begin{equation}
H^{\theta} \Psi^{\theta} = E^{\theta} \Psi^{\theta},
\qquad
H^{\theta} = U(\theta) H U^{-1}(\theta).
\end{equation}

In the coupled-channel basis, the radial equation for channel $j$ reads
\begin{eqnarray}
\label{S-eq}
&&
\left[
\frac{1}{2\mu_{j}}
\left(
-\frac{d^{2}}{dr^{2}}
-\frac{2}{r}\frac{d}{dr}
+\frac{l_{j}(l_{j}+1)}{r^{2}}
\right)
e^{-2i\theta}
+W_{j}
\right]R_{j}^{\theta}(r)
\nonumber \\
&&\qquad
+\sum_{k}V_{jk}\left(re^{i\theta}\right)
R_{k}^{\theta}(r)
=
ER_{j}^{\theta}(r).
\end{eqnarray}
Here $W_j$, $\mu_j$, and $l_j$ denote the threshold energy, reduced mass, and orbital angular momentum in channel $j$, respectively. 
The off-diagonal elements of $V_{jk}$ couple different channels. 
We derive the effective interaction potentials for the $\Xi_b^{(\ast,\prime)} \bar{B}^{(\ast)}$ and $\Xi_b^{(\ast,\prime)} B^{(\ast)}$ systems within the OBE model. 
The OBE potential includes light scalar, pseudoscalar, and vector meson exchange. 
Once the coupling constants, form factor, and cutoff parameter are specified, the potential matrix is constructed for the GEM--CSM calculation.

We use the complex scaling angle $\theta=30^\circ$ for the main cutoff scan. 
Each partial-wave radial function is expanded in $N=25$ Gaussian basis functions, with their ranges distributed geometrically from $r_{\min}=0.2~\mathrm{GeV}^{-1}$ to $r_{\max}=25~\mathrm{GeV}^{-1}$, corresponding to approximately $0.0395$--$4.933~\mathrm{fm}$.
These values specify the Gaussian basis ranges; the radial integrals extend from zero to infinity. 
The Gaussian basis represents both the short-range interaction region and the long-range tail of a weakly bound state.
From the resulting eigenfunctions, we calculate the root-mean-square radii and channel components to characterize the spatial extent and dominant configurations of the candidate states. 
For bound states, ordinary wave-function normalization gives channel probabilities, and the root-mean-square radius characterizes the baryon--meson separation. 
For resonance eigenfunctions of the complex-scaled Hamiltonian, we use the $c$-product. 
In this normalization, $|R_i^\theta(r)|^2$ cannot be interpreted as an ordinary probability density~\cite{Homma:1997wtc,Lin:2023ihj,Shimizu:2016rrd}.

For resonances, the channel component $P_i$ has no ordinary probabilistic interpretation. 
The real part of $P_i$ can be negative or, in some cases, exceed $1$.
In this work, we use $P_i$ primarily as an indicator of the relative contributions of different coupled channels to the resonance wave function. 
We identify the dominant channel of a candidate state mainly from the relative values of $\mathrm{Re}(P_i)$. 
The imaginary part, $\mathrm{Im}(P_i)$, is part of the complex channel norm and does not by itself determine a partial decay width.

To avoid misidentifying continuum eigenvalues generated by basis discretization as physical states, we use the following consistent criteria. 
At fixed $\Lambda$, we identify a bound state by a discrete eigenvalue that is real within numerical accuracy and lies below the lowest retained threshold in that sector. 
As $\Lambda$ varies, we use continuity to track a pole along a branch. 
For a resonance, we require an isolated complex eigenvalue separated from the rotated continua and approximately stationary as $\theta$ varies.
Its energy is $E=E_r-i\Gamma/2$, with $\Gamma>0$.
Convergence of the pole positions, complex radii, and channel components with respect to the Gaussian basis parameters is also required. 

Specifically, $R_i^\theta(r)$ denotes the radial wave function of the $i$th coupled-channel component, with radial integration measure $r^2dr$. 
Using the bilinear $c$-product, we define
\begin{equation}
\mathcal{N}_c
=\sum_i\int_0^\infty
r^2\left[R_i^\theta(r)\right]^2dr.
\end{equation}
No complex conjugation is applied to the radial functions in these expressions.

The mean-square radius is defined as
\begin{equation}
r_{\mathrm{RMS}}^2
=e^{2i\theta}
\frac{
\displaystyle\sum_i\int_0^\infty
r^4\left[R_i^\theta(r)\right]^2dr
}{
\mathcal{N}_c
}.
\label{eq:cproduct_rms}
\end{equation}
Here, the factor $e^{2i\theta}$ follows from the transformed radius operator,
$U(\theta)r^2U^{-1}(\theta)=e^{2i\theta}r^2$.
The root-mean-square radius is
$r_{\mathrm{RMS}}=\sqrt{r_{\mathrm{RMS}}^2}$.

The corresponding channel component is defined as
\begin{equation}
P_i=
\frac{
\displaystyle\int_0^\infty
r^2\left[R_i^\theta(r)\right]^2dr
}{
\mathcal{N}_c
}.
\label{eq:cproduct_channel}
\end{equation}
By construction, these components satisfy
\begin{equation}
\sum_i P_i=1.
\label{eq:cproduct_norm}
\end{equation}

For resonances, both $r_{\mathrm{RMS}}$ and $P_i$ are generally complex. 
The complex radius is used as a structural diagnostic.
For an isolated, relatively narrow resonance with converged matrix elements, its real part may provide a qualitative indication of the spatial extent. 
The imaginary part is retained as part of the complex expectation value. 
Both parts should be stable against variations of the scaling angle within the converged region. 
The square-root branch is followed continuously along each pole trajectory.

The molecular interpretation of a candidate is assessed jointly from its proximity to the relevant thresholds, evolution with the cutoff parameter $\Lambda$, width, complex radius, $S$-wave content, and channel composition. 
A spatial scale of order $1~\mathrm{fm}$ is treated only as a qualitative reference for discussing sensitivity to short-distance dynamics. 
It does not, by itself, establish or exclude a molecular interpretation.

\subsection{Effective Lagrangians}

Consistent with heavy-quark and chiral symmetries~\cite{Wise:1992hn,Burdman:1992gh,Falk:1992cx,Liu:2011xc}, the relevant effective Lagrangians can be written as: 
\begin{eqnarray}
\mathcal{L}_{H}
&=& g_{S}
\langle
\bar{H}^{(\bar{Q})}_{a}\sigma H^{(\bar{Q})}_{b}
\rangle
+ i g
\langle
\bar{H}^{(\bar{Q})}_{a}
\gamma_{\mu}A^{\mu}_{ab}\gamma_{5}
H^{(\bar{Q})}_{b}
\rangle
\nonumber\\
&& -i\beta
\langle
\bar{H}^{(\bar{Q})}_{a}v_{\mu}
\left(\mathcal{V}^{\mu}_{ab}-\rho^{\mu}_{ab}\right)
H^{(\bar{Q})}_{b}
\rangle
\nonumber\\
&& +i\lambda
\langle
\bar{H}^{(\bar{Q})}_{a}
\sigma_{\mu\nu}F^{\mu\nu}(\rho)
H^{(\bar{Q})}_{b}
\rangle,
\label{lag1}\\
\mathcal{L}_{\mathcal{B}_{\bar{3}}}
&=& l_{B}
\langle
\bar{\mathcal{B}}_{\bar{3}}
\sigma\mathcal{B}_{\bar{3}}
\rangle
+i\beta_{B}
\langle
\bar{\mathcal{B}}_{\bar{3}}v^{\mu}
(\mathcal{V}_{\mu}-\rho_{\mu})
\mathcal{B}_{\bar{3}}
\rangle,
\label{lag2}\\
\mathcal{L}_{\mathcal{B}_{6}}
&=& l_{S}
\langle
\bar{\mathcal{S}}_{\mu}\sigma\mathcal{S}^{\mu}
\rangle
-\frac{3}{2}g_{1}
\varepsilon^{\mu\nu\lambda\kappa}v_{\kappa}
\langle
\bar{\mathcal{S}}_{\mu}A_{\nu}\mathcal{S}_{\lambda}
\rangle
\nonumber\\
&& +i\beta_{S}
\langle
\bar{\mathcal{S}}_{\mu}v_{\alpha}
\left(\mathcal{V}^{\alpha}_{ab}-\rho^{\alpha}_{ab}\right)
\mathcal{S}^{\mu}
\rangle
+\lambda_{S}
\langle
\bar{\mathcal{S}}_{\mu}
F^{\mu\nu}(\rho)\mathcal{S}_{\nu}
\rangle,
\nonumber\\
\\
\mathcal{L}_{\mathcal{B}_{\bar{3}}\mathcal{B}_{6}}
&=& i g_{4}
\langle
\bar{\mathcal{S}^{\mu}}A_{\mu}\mathcal{B}_{\bar{3}}
\rangle
+i\lambda_{I}
\varepsilon^{\mu\nu\lambda\kappa}v_{\mu}
\langle
\bar{\mathcal{S}}_{\nu}
F_{\lambda\kappa}\mathcal{B}_{\bar{3}}
\rangle
+\mathrm{h.c.}
\label{lag3}
\end{eqnarray}

In the bottom sector ($Q=b$), the doublet field $H^{(\bar{Q})}$ comprises the pseudoscalar and vector meson fields $\tilde{{P}} = \left(B^+,\,B^0\right)^T$ and $\tilde{{P}}^* = \left(B^{*+},\,B^{*0}\right)^T$, respectively.
Its Dirac conjugate $\bar{H}^{(\bar{Q})}$ satisfies $\bar{H}^{(\bar{Q})} = \gamma_0 H^{(\bar{Q})\dagger} \gamma_0$.
The heavy-baryon superfield $\mathcal{S}$ belongs to the flavor-sextet representation $6_F$ and contains the $J^P=1/2^+$ field $\mathcal{B}_6$ and the $J^P=3/2^+$ field $\mathcal{B}^*_6$. 
The heavy-meson doublet and the heavy-baryon superfield are given by
\begin{eqnarray}
H^{(\bar{Q})}
&=&
[\tilde{P}^{*\mu}\gamma_{\mu}-\tilde{P}\gamma_{5}]
\frac{1-\rlap{\slash}v}{2},
\\
\mathcal{S}_{\mu}
&=&
-\sqrt{\frac{1}{3}}
(\gamma_{\mu}+v_{\mu})\gamma^{5}\mathcal{B}_{6}
+\mathcal{B}^{*}_{6\mu}.
\end{eqnarray}

The axial-vector and vector currents entering the Lagrangians are defined by
\begin{eqnarray}
A_{\mu}
&=& \frac{1}{2}
\left(
\xi^{\dagger}\partial_{\mu}\xi
-
\xi\partial_{\mu}\xi^{\dagger}
\right)
= \frac{i}{f_{\pi}}\partial_{\mu}\mathbb{P}
+\cdots ,
\\
\mathcal{V}_{\mu}
&=& \frac{1}{2}
\left(
\xi^{\dagger}\partial_{\mu}\xi
+
\xi\partial_{\mu}\xi^{\dagger}
\right)
= \frac{1}{2f_{\pi}^{2}}
\left[
\mathbb{P},\partial_{\mu}\mathbb{P}
\right]
+\cdots .
\end{eqnarray}
Here the chiral field $\xi$ is defined as $\xi = \exp(i\mathbb{P}/f_{\pi})$, where we take $f_{\pi} = 132~\mathrm{MeV}$ for the pion decay constant.
$\mathbb{P}$ and $\mathbb{V}$ denote the pseudoscalar and vector meson matrices, respectively.
We also define $\rho_{ba}^{\mu} = ig_V\mathbb{V}_{ba}^{\mu}/\sqrt{2}$, with the field-strength tensor given by $F^{\mu\nu}(\rho) = \partial^{\mu}\rho^{\nu} - \partial^{\nu}\rho^{\mu} + [\rho^{\mu},\rho^{\nu}]$.
The explicit forms of the matrices $\mathcal{B}_{\bar{3}}$, $\mathcal{B}_6^{(*)}$, $\mathbb{P}$, and $\mathbb{V}$ are given by
\begin{eqnarray*}
\mathcal{B}_{\bar{3}}
&{}={}&
\begin{pmatrix}
0 & \Lambda_b^0 & \Xi_b^0 \\
-\Lambda_b^0 & 0 & \Xi_b^- \\
-\Xi_b^0 & -\Xi_b^- & 0
\end{pmatrix},
\\[1.0em]
\mathcal{B}_{6}^{(*)}
&{}={}&
\begin{pmatrix}
\Sigma_b^{+}
&
\dfrac{\Sigma_b^0}{\sqrt{2}}
&
\dfrac{\Xi_b^{(\prime,*)0}}{\sqrt{2}}
\\
\dfrac{\Sigma_b^0}{\sqrt{2}}
&
\Sigma_b^{-}
&
\dfrac{\Xi_b^{(\prime,*)-}}{\sqrt{2}}
\\
\dfrac{\Xi_b^{(\prime,*)0}}{\sqrt{2}}
&
\dfrac{\Xi_b^{(\prime,*)-}}{\sqrt{2}}
&
\Omega_b^{(*)-}
\end{pmatrix},
\\[1.0em]
\mathbb{P}
&{}={}&
\begin{pmatrix}
\dfrac{\pi^0}{\sqrt{2}}+\dfrac{\eta}{\sqrt{6}}
&
\pi^+
&
K^+
\\
\pi^-
&
-\dfrac{\pi^0}{\sqrt{2}}+\dfrac{\eta}{\sqrt{6}}
&
K^0
\\
K^-
&
\bar{K}^0
&
-\dfrac{2}{\sqrt{6}}\eta
\end{pmatrix},
\\[1.0em]
\mathbb{V}
&{}={}&
\begin{pmatrix}
\dfrac{\rho^0}{\sqrt{2}}+\dfrac{\omega}{\sqrt{2}}
&
\rho^+
&
K^{*+}
\\
\rho^-
&
-\dfrac{\rho^0}{\sqrt{2}}+\dfrac{\omega}{\sqrt{2}}
&
K^{*0}
\\
K^{*-}
&
\bar{K}^{*0}
&
\phi
\end{pmatrix}.
\end{eqnarray*}

Expanding the heavy-meson Lagrangian in component fields gives the interactions
\begin{eqnarray}
\mathcal{L}_{\tilde{\mathcal{P}}^{(*)}\tilde{\mathcal{P}}^{(*)}\sigma}
&=&
-2g_S
\tilde{\mathcal{P}}_b^{\dagger}
\tilde{\mathcal{P}}_b\sigma
-
2g_S
\tilde{\mathcal{P}}_b^{*}\cdot
\tilde{\mathcal{P}}_b^{*\dagger}\sigma ,
\\
\mathcal{L}_{\tilde{\mathcal{P}}^{(*)}\tilde{\mathcal{P}}^{(*)}\mathbb{P}}
&=&
\frac{2g}{f_{\pi}}
\left(
\tilde{\mathcal{P}}_{a\lambda}^{*\dagger}
\tilde{\mathcal{P}}_b
+
\tilde{\mathcal{P}}_{a}^{\dagger}
\tilde{\mathcal{P}}^{*}_{b\lambda}
\right)
\partial^{\lambda}\mathbb{P}_{ab}
\nonumber\\
&&
+
i\frac{2g}{f_{\pi}}
v^{\alpha}
\varepsilon_{\alpha\mu\nu\lambda}
\tilde{\mathcal{P}}_{a}^{*\mu\dagger}
\tilde{\mathcal{P}}_b^{*\lambda}
\partial^{\nu}\mathbb{P}_{ab},
\\
\mathcal{L}_{\tilde{\mathcal{P}}^{(*)}\tilde{\mathcal{P}}^{(*)}\mathbb{V}}
&=&
\sqrt{2}\beta g_V
\tilde{\mathcal{P}}_a^{\dagger}
\tilde{\mathcal{P}}_b
v\cdot\mathbb{V}_{ab}
\nonumber\\
&&
-
2\sqrt{2}\lambda g_V
v^{\lambda}
\varepsilon_{\lambda\mu\alpha\beta}
\left(
\tilde{\mathcal{P}}_{a}^{*\mu\dagger}
\tilde{\mathcal{P}}_b
+
\tilde{\mathcal{P}}_a^{\dagger}
\tilde{\mathcal{P}}_b^{*\mu}
\right)
\partial^{\alpha}\mathbb{V}^{\beta}_{ab}
\nonumber\\
&&
-
\sqrt{2}\beta g_V
\tilde{\mathcal{P}}_a^{*\dagger}\cdot
\tilde{\mathcal{P}}_b^*
v\cdot\mathbb{V}_{ab}
\nonumber\\
&&
-
i2\sqrt{2}\lambda g_V
\tilde{\mathcal{P}}_a^{*\mu\dagger}
\tilde{\mathcal{P}}_b^{*\nu}
\left(
\partial_{\mu}\mathbb{V}_{\nu}
-
\partial_{\nu}\mathbb{V}_{\mu}
\right)_{ab}.
\end{eqnarray}

The corresponding heavy-baryon interactions are
\begin{eqnarray}
\mathcal{L}_{\mathcal{B}_{\bar{3}}\mathcal{B}_{\bar{3}}\sigma}
&=&
l_B
\left\langle
\bar{\mathcal{B}}_{\bar{3}}\sigma
\mathcal{B}_{\bar{3}}
\right\rangle ,
\\
\mathcal{L}_{\mathcal{B}_{6}^{(*)}\mathcal{B}_{6}^{(*)}\sigma}
&=&
-l_S
\left\langle
\bar{\mathcal{B}}_6\sigma\mathcal{B}_6
\right\rangle
+
l_S
\left\langle
\bar{\mathcal{B}}_{6\mu}^{*}
\sigma\mathcal{B}_6^{*\mu}
\right\rangle
\nonumber\\
&&
-\frac{l_S}{\sqrt{3}}
\left\langle
\bar{\mathcal{B}}_{6\mu}^{*}\sigma
\left(
\gamma^{\mu}+v^{\mu}
\right)
\gamma^5\mathcal{B}_6
\right\rangle
+\mathrm{h.c.},
\\
\mathcal{L}_{\mathcal{B}_{\bar{3}}\mathcal{B}_{\bar{3}}\mathbb{V}}
&=&
\frac{1}{\sqrt{2}}\beta_B g_V
\left\langle
\bar{\mathcal{B}}_{\bar{3}}
v\cdot\mathbb{V}
\mathcal{B}_{\bar{3}}
\right\rangle ,
\\
\mathcal{L}_{\mathcal{B}_6^{(*)}\mathcal{B}_6^{(*)}\mathbb{P}}
&=&
i\frac{g_1}{2f_{\pi}}
\varepsilon^{\mu\nu\lambda\kappa}v_{\kappa}
\left\langle
\bar{\mathcal{B}}_6
\gamma_{\mu}\gamma_{\lambda}
\partial_{\nu}\mathbb{P}
\mathcal{B}_6
\right\rangle
\nonumber\\
&&
+i\frac{\sqrt{3}g_1}{2f_{\pi}}
v_{\kappa}\varepsilon^{\mu\nu\lambda\kappa}
\left\langle
\bar{\mathcal{B}}_{6\mu}^*
\partial_{\nu}\mathbb{P}
\gamma_{\lambda}\gamma^5
\mathcal{B}_6
\right\rangle
+\mathrm{h.c.}
\nonumber\\
&&
-i\frac{3g_1}{2f_{\pi}}
\varepsilon^{\mu\nu\lambda\kappa}v_{\kappa}
\left\langle
\bar{\mathcal{B}}_{6\mu}^{*}
\partial_{\nu}\mathbb{P}
\mathcal{B}_{6\lambda}^{*}
\right\rangle ,
\\
\mathcal{L}_{\mathcal{B}_6^{(*)}\mathcal{B}_6^{(*)}\mathbb{V}}
&=&
-\frac{\beta_Sg_V}{\sqrt{2}}
\left\langle
\bar{\mathcal{B}}_6
v\cdot\mathbb{V}
\mathcal{B}_6
\right\rangle
\nonumber\\
&&
-i\frac{\lambda_Sg_V}{3\sqrt{2}}
\left\langle
\bar{\mathcal{B}}_6
\gamma_{\mu}\gamma_{\nu}
\left(
\partial^{\mu}\mathbb{V}^{\nu}
-
\partial^{\nu}\mathbb{V}^{\mu}
\right)
\mathcal{B}_6
\right\rangle
\nonumber\\
&&
-\frac{\beta_Sg_V}{\sqrt{6}}
\left\langle
\bar{\mathcal{B}}_{6\mu}^*
v\cdot\mathbb{V}
\left(
\gamma^{\mu}+v^{\mu}
\right)
\gamma^5
\mathcal{B}_6
\right\rangle
\nonumber\\
&&
-i\frac{\lambda_Sg_V}{\sqrt{6}}
\left\langle
\bar{\mathcal{B}}_{6\mu}^*
\left(
\partial^{\mu}\mathbb{V}^{\nu}
-
\partial^{\nu}\mathbb{V}^{\mu}
\right)
\left(
\gamma_{\nu}+v_{\nu}
\right)
\gamma^5
\mathcal{B}_6
\right\rangle
\nonumber\\
&&
+\frac{\beta_Sg_V}{\sqrt{2}}
\left\langle
\bar{\mathcal{B}}_{6\mu}^*
v\cdot\mathbb{V}
\mathcal{B}_6^{*\mu}
\right\rangle
\nonumber\\
&&
+i\frac{\lambda_Sg_V}{\sqrt{2}}
\left\langle
\bar{\mathcal{B}}_{6\mu}^*
\left(
\partial^{\mu}\mathbb{V}^{\nu}
-
\partial^{\nu}\mathbb{V}^{\mu}
\right)
\mathcal{B}_{6\nu}^*
\right\rangle
+\mathrm{h.c.},
\\
\mathcal{L}_{\mathcal{B}_{\bar{3}}\mathcal{B}_6^{(*)}\mathbb{V}}
&=&
-\frac{\lambda_Ig_V}{\sqrt{6}}
\varepsilon^{\mu\nu\lambda\kappa}v_{\mu}
\left\langle
\bar{\mathcal{B}}_6
\gamma^5\gamma_{\nu}
\left(
\partial_{\lambda}\mathbb{V}_{\kappa}
-
\partial_{\kappa}\mathbb{V}_{\lambda}
\right)
\mathcal{B}_{\bar{3}}
\right\rangle
\nonumber\\
&&
-\frac{\lambda_Ig_V}{\sqrt{2}}
\varepsilon^{\mu\nu\lambda\kappa}v_{\mu}
\left\langle
\bar{\mathcal{B}}_{6\nu}^*
\left(
\partial_{\lambda}\mathbb{V}_{\kappa}
-
\partial_{\kappa}\mathbb{V}_{\lambda}
\right)
\mathcal{B}_{\bar{3}}
\right\rangle \nonumber\\ && +\mathrm{h.c.},
\\
\mathcal{L}_{\mathcal{B}_{\bar{3}}\mathcal{B}_6^{(*)}\mathbb{P}}
&=&
-\sqrt{\frac{1}{3}}
\frac{g_4}{f_{\pi}}
\left\langle
\bar{\mathcal{B}}_6
\gamma^5
\left(
\gamma^{\mu}+v^{\mu}
\right)
\partial_{\mu}\mathbb{P}
\mathcal{B}_{\bar{3}}
\right\rangle
\nonumber\\
&&
-\frac{g_4}{f_{\pi}}
\left\langle
\bar{\mathcal{B}}_{6\mu}^*
\partial^{\mu}\mathbb{P}
\mathcal{B}_{\bar{3}}
\right\rangle
+\mathrm{h.c.}.
\end{eqnarray}
\subsection{One-Boson-Exchange Potentials}
The pion-exchange couplings are adopted from phenomenological analyses based on the measured $D^*\to D\pi$ and $\Sigma_c^{(*)}\to\Lambda_c\pi$ decay widths, together with heavy-quark symmetry relations and quark-model estimates~\cite{Liu:2011xc,Isola:2003fh}.
At leading order in the heavy-quark expansion, heavy-quark flavor symmetry allows the corresponding bottom-sector couplings to be taken as equal to their charm-sector counterparts. 
Other heavy-baryon couplings are estimated within a constituent-quark model, using nucleon--meson couplings to constrain the corresponding light-quark interactions~\cite{Liu:2011xc}.
For the heavy-meson coupling to the scalar $\sigma$, we adopt $g_S=\frac{\tilde g}{2\sqrt{6}}$, where $\tilde g$ is the nonderivative coupling governing the $D(0^+)\to D(0^-)\pi$ transition in the chiral-multiplet framework~\cite{Bardeen:2003kt}.
We take $\beta=0.9$, as motivated by vector meson dominance (VMD), and adopt $\lambda=0.56~\mathrm{GeV}^{-1}$ from Ref.~\cite{Isola:2003fh}, where it is estimated by matching the effective-theory prediction for the $B\to K^*$ form factor to results from light-cone sum rules and lattice QCD. 
The numerical values of these parameters are summarized in Table~\ref{coupling}.

\begin{table}[!htbp]
\caption{Coupling constants used in the present calculation \cite{Liu:2011xc}.
\label{coupling}}
\centering  
\begin{tabular}{ccccccccccc}
\hline
\hline
   $l_B$  ~~&~~  $\beta_Bg_V$ ~~&~~ $l_S$ ~~&~~ $g_1$  ~~&~~ $\lambda_Sg_V~(\text{GeV}^{-1})$  ~~&~~ $\beta g_V$\\
    $-$3.65    &$-$6.00             &7.30      &1.00    &19.20      &5.22    \\\hline
    $\beta_Sg_V$      &$g_S$       &$g_4$      &$\lambda_Ig_V~(\text{GeV}^{-1})$     &$\lambda g_V~(\text{GeV}^{-1})$     &$g$\\
    12.00     &0.76      &1.06       &$-$6.80                     &3.25     &0.59 \\
\hline
\hline
\end{tabular}
\end{table}

We use these Lagrangians to derive the interaction potentials in momentum space.
In the Breit approximation, the effective potential takes the form
\begin{eqnarray}\label{breit}
\mathcal{V}^{P_{1}P_{2}\to P_{3}P_{4}}(\bm{q}) &=&
          -\frac{\mathcal{M}(P_{1}P_{2}\to P_{3}P_{4})}
          {4\sqrt{m_{1}m_{2}m_{3}m_{4}}},
\end{eqnarray}
where $\mathcal{M}(P_1 P_2 \to P_3 P_4)$ denotes the scattering amplitude and $m_i$ is the mass of particle $P_i$.

Including a form factor at each vertex, we obtain the coordinate-space potential by Fourier transformation.
\begin{eqnarray}
\mathcal{V}(\bm{r}) &=&
          \int\frac{d^3\bm{q}}{(2\pi)^3}
          e^{i\bm{q}\cdot\bm{r}}
          \mathcal{V}(\bm{q})
          \mathcal{F}^2(q^2,m_E^2).
\end{eqnarray}
For the vertex form factor, we use the monopole parametrization
\begin{equation}
 \mathcal{F}(q^2,m_E^2)=\frac{\Lambda^2-m_E^2}{\Lambda^2-q^2},
\end{equation}
where $\Lambda$, $m_E$, and $q$ denote the cutoff parameter, the mass of the exchanged meson, and the four-momentum transfer, respectively. 
The monopole form factor parametrizes the vertex dependence on the exchanged momentum and suppresses large momentum transfers. 
As a phenomenological parameter, $\Lambda$ is usually taken to be around $1~\mathrm{GeV}$.

For coupled-channel transitions, the thresholds of the initial and final channels are generally different, and the exchanged meson in an off-diagonal transition therefore carries a nonzero energy transfer. 
For a general scattering process $P_1 P_2\to P_3 P_4$, the four-momentum of the exchanged meson is written as $q^\mu=(q_0,\mathbf q)$.
In the nonrelativistic approximation, the energies of the incoming and outgoing heavy hadrons are approximated by their rest masses.
Thus, the energy transfer $q_0$ is mainly determined by the mass differences between the heavy hadrons in the initial and final channels. 
We denote this energy transfer by $q_i$ and define the effective mass of the exchanged meson by
\begin{equation}
m_{E,i}^{2}=m_{E}^{2}-q_{i}^{2}.
\end{equation}
The same energy transfer also enters the cutoff parameter in the monopole form factor, giving
\begin{equation}
\Lambda_{i}^{2}=\Lambda^{2}-q_{i}^{2}.
\end{equation}

Table~\ref{channels} lists the coupled channels and their $S$- and $D$-wave components.

\begin{table}[!htbp]
\centering
\renewcommand{\arraystretch}{1.8}
\caption{Channels of the $\Xi_b^{(\prime,*)}\bar{B}^{(*)}$ system included in our calculation. 
Here, ``--'' indicates that the corresponding channel is absent.
For $J^P=5/2^-$, only the ${}^{6}S_{5/2}$ component is retained in the numerical calculations.}
\label{channels}
\resizebox{\columnwidth}{!}{%
\begin{tabular}{ccccc}
\hline\hline
$J^P$
& $\Xi_b\bar{B}^{*}$
& $\Xi_b^{*}\bar{B}$
& $\Xi_b^{\prime}\bar{B}^{*}$
& $\Xi_b^{*}\bar{B}^{*}$ \\
\hline

$\dfrac{1}{2}^{-}$
& $\bigl|{}^{2}S_{1/2}\bigr\rangle/
   \bigl|{}^{4}D_{1/2}\bigr\rangle$
& --
& $\bigl|{}^{2}S_{1/2}\bigr\rangle/
   \bigl|{}^{4}D_{1/2}\bigr\rangle$
& $\bigl|{}^{2}S_{1/2}\bigr\rangle/
   \bigl|{}^{4,6}D_{1/2}\bigr\rangle$
\\[1mm]

$\dfrac{3}{2}^{-}$
& $\bigl|{}^{4}S_{3/2}\bigr\rangle/
   \bigl|{}^{2,4}D_{3/2}\bigr\rangle$
& $\bigl|{}^{4}S_{3/2}\bigr\rangle/
   \bigl|{}^{4}D_{3/2}\bigr\rangle$
& $\bigl|{}^{4}S_{3/2}\bigr\rangle/
   \bigl|{}^{2,4}D_{3/2}\bigr\rangle$
& $\bigl|{}^{4}S_{3/2}\bigr\rangle/
   \bigl|{}^{2,4,6}D_{3/2}\bigr\rangle$
\\[1mm]

$\dfrac{5}{2}^{-}$
& --
& --
& --
& $\bigl|{}^{6}S_{5/2}\bigr\rangle/
   \bigl|{}^{2,4,6}D_{5/2}\bigr\rangle$
\\

\hline\hline
\end{tabular}%
}
\end{table}


With the above definitions and prescriptions, the one-boson-exchange (OBE) effective interaction potential for the
$\Xi_b{B}^{*}\to\Xi_b{B}^{*}$ channel is written as
\begin{align}
V(r)
={}&
2l_Bg_S\,
\boldsymbol{\epsilon}_2\cdot
\boldsymbol{\epsilon}_4^{\dagger}\,
Y(\Lambda,m_\sigma,r)
\nonumber\\
&+
\frac{\mathcal G(I)}{4}
\beta\beta_Bg_V^2\,
\boldsymbol{\epsilon}_2\cdot
\boldsymbol{\epsilon}_4^{\dagger}\,
Y(\Lambda,m_\rho,r)
\nonumber\\
&-
\frac{1}{4}
\beta\beta_Bg_V^2\,
\boldsymbol{\epsilon}_2\cdot
\boldsymbol{\epsilon}_4^{\dagger}\,
Y(\Lambda,m_\omega,r).
\label{eq:V11-Xib-Bbarstar}
\end{align}

Here $\mathcal{G}(I)$ is the isospin factor. 
It takes the values $1$ and $-3$ for $I=1$ and $I=0$, respectively.
The radial function $Y(\Lambda,m,r)$ is defined by

\begin{equation}
\resizebox{0.88\columnwidth}{!}{$\displaystyle
Y(\Lambda,m,{r})
=
\frac{1}{4\pi r}(e^{-mr}-e^{-\Lambda r})
-\frac{\Lambda^2-m^2}{8\pi \Lambda}e^{-\Lambda r}
$}
\end{equation}

In the calculations, the action of the spin--spin operator $\mathcal{O}^{i,j}$ in the partial-wave basis is represented by the matrix element $\left\langle {}^{2s'+1}L'_{J'} \left| \mathcal{O}^{i,j} \right| {}^{2s+1}L_J \right\rangle$, where $\left|{}^{2s+1}L_J\right\rangle$ and $\left|{}^{2s'+1}L'_{J'}\right\rangle$ are the initial- and final-state spin--orbital coupled basis states, respectively. 
For the $J^P=1/2^-$ and $J^P=3/2^-$ channels, the derivation of the one-boson-exchange (OBE) effective interaction potentials follows the same procedure. 
The coupling coefficients used in the calculations are listed in Tables~\ref{coupling} and~\ref{coupled}.

We include coupled-channel effects and study the interactions among the $\Xi_b B^*$, $\Xi_b^* B$, $\Xi_b^{\prime} B^*$, and $\Xi_b^* B^*$ channels in sectors with $I=0,1$ and $J^P=1/2^-,3/2^-$.
In this hadron-channel ordering, the potential has the block structure

\begin{eqnarray*}
V
&{}={}&
\begin{pmatrix}
\mathcal{V}^{11} & \mathcal{V}^{12} & \mathcal{V}^{13} & \mathcal{V}^{14} \\
\mathcal{V}^{21} & \mathcal{V}^{22} & \mathcal{V}^{23} & \mathcal{V}^{24} \\
\mathcal{V}^{31} & \mathcal{V}^{32} & \mathcal{V}^{33} & \mathcal{V}^{34} \\
\mathcal{V}^{41} & \mathcal{V}^{42} & \mathcal{V}^{43} & \mathcal{V}^{44}
\end{pmatrix} \\
&{}={}&
\begin{pmatrix}
\mathcal{V}^{\Xi_b B^{*} \to \Xi_b B^{*}} &
\mathcal{V}^{\Xi_b B^{*} \to \Xi_b^* B} &
\mathcal{V}^{\Xi_b B^{*} \to \Xi'_b B^{*}} &
\mathcal{V}^{\Xi_b B^{*} \to \Xi_b^* B^{*}} \\

\mathcal{V}^{\Xi_b^* B \to \Xi_b B^{*}} &
\mathcal{V}^{\Xi_b^* B \to \Xi_b^* B} &
\mathcal{V}^{\Xi_b^* B \to \Xi'_b B^{*}} &
\mathcal{V}^{\Xi_b^* B \to \Xi_b^* B^{*}} \\

\mathcal{V}^{\Xi'_b B^{*} \to \Xi_b B^{*}} &
\mathcal{V}^{\Xi'_b B^{*} \to \Xi_b^* B} &
\mathcal{V}^{\Xi'_b B^{*} \to \Xi'_b B^{*}} &
\mathcal{V}^{\Xi'_b B^{*} \to \Xi_b^* B^{*}} \\

\mathcal{V}^{\Xi_b^* B^{*} \to \Xi_b B^{*}} &
\mathcal{V}^{\Xi_b^* B^{*} \to \Xi_b^* B} &
\mathcal{V}^{\Xi_b^* B^{*} \to \Xi'_b B^{*}} &
\mathcal{V}^{\Xi_b^* B^{*} \to \Xi_b^* B^{*}}
\end{pmatrix}.
\end{eqnarray*}
\renewcommand\tabcolsep{0.3cm}
\renewcommand{\arraystretch}{1.7}

\begin{table}[htbp]
\centering
\caption{Coupling parameters and definitions of $q_i$ adopted in our calculation \cite{Yang:2017qan}.}
\label{coupled}
\renewcommand{\arraystretch}{1.25}
\begin{tabular}{cccc}
\hline\hline
$\mathbb{A}=l_B g_S$ 
~& $\mathbb{B}=\beta\beta_B g_V^2$ 
~& $\mathbb{C}=g g_4/f_\pi^2$ 
~& $\mathbb{D}=\lambda\lambda_I g_V^2$ \\

$\mathbb{A}'=l_S g_S$ 
~& $\mathbb{B}'=\beta\beta_S g_V^2$ 
~& $\mathbb{C}'=g g_1/f_\pi^2$ 
~& $\mathbb{D}'=\lambda\lambda_S g_V^2$ \\

\multicolumn{4}{c}{
$
m_i^2=m^2-q_i^2,\quad
m_i^{\prime\,2}=q_i^2-m^2,\quad
q_i^2=
\left(
\frac{
M_A^2+M_D^2-M_C^2-M_B^2
}{
2(M_C+M_D)
}
\right)^2
$
} \\

\multicolumn{2}{c}{$m_{\Xi_b}=5795.0~\mathrm{MeV}$}
& \multicolumn{2}{c}{$m_{\Xi_b^{\prime}}=5935.0~\mathrm{MeV}$} \\

\multicolumn{2}{c}{$m_{\Xi_b^{*}}=5955.0~\mathrm{MeV}$}
& \multicolumn{2}{c}{$m_{B}=5279.495~\mathrm{MeV}$} \\
\multicolumn{4}{c}{$m_{B^{*}}=5324.7~\mathrm{MeV}$} \\
\hline\hline
\end{tabular}
\end{table}
\twocolumngrid

\section{Numerical Results and Discussion}
\label{sec:results}

\subsection{Hidden-bottom strange $\Xi_b^{(*,\prime)}B^{(*)}$ coupled systems}
After obtaining the OBE potential matrix for the $\Xi_b^{(\ast,\prime)}B^{(\ast)}$ systems, we solve the coupled-channel Schr\"odinger equation using GEM--CSM.
We vary only the cutoff parameter $\Lambda$, scanning the range $800\text{--}1100~\mathrm{MeV}$. 
This scan probes the effect of short-range regularization on the total interaction and tests the continuity of the pole trajectories. 
Each branch follows a pole as the cutoff varies. 
A solution within this cutoff range is a starting point for assessing a candidate. 
We also examine each pole's stability as the complex scaling angle varies, its position relative to the relevant thresholds, and the width, spatial extent, and channel composition of the state.

We systematically investigate the hidden-bottom $\Xi_b^{(\ast,\prime)}B^{(\ast)}$ systems in the four sectors with $I(J^P)=0(1/2^-)$, $1(1/2^-)$, $0(3/2^-)$, and $1(3/2^-)$. 
The main coupled channels included in the calculation are $\Xi_bB^*/\Xi_b^*B/\Xi_b^{\prime}B^*/\Xi_b^*B^*$. 
The effective-potential analysis shows that $\sigma$ exchange generally provides intermediate-range attraction, whereas the combined contribution from $\rho$ and $\omega$ exchange exhibits a strong isospin dependence. 
In systems containing $\Xi_bB^*$ and $\Xi_b^*B$, off-diagonal matrix elements mix the retained channels and can shift the pole positions. 
The combined meson-exchange contributions yield stronger effective attraction overall in the isoscalar ($I=0$) channels than in the isovector ($I=1$) channels. 
Bound-state formation depends on the interplay of diagonal interactions, channel thresholds, and off-diagonal couplings. 
It cannot be assessed solely from the depth of a single-channel potential well.

\begin{figure*}[!t]
    \centering
    \includegraphics[
        width=0.85\textwidth,
        keepaspectratio
    ]{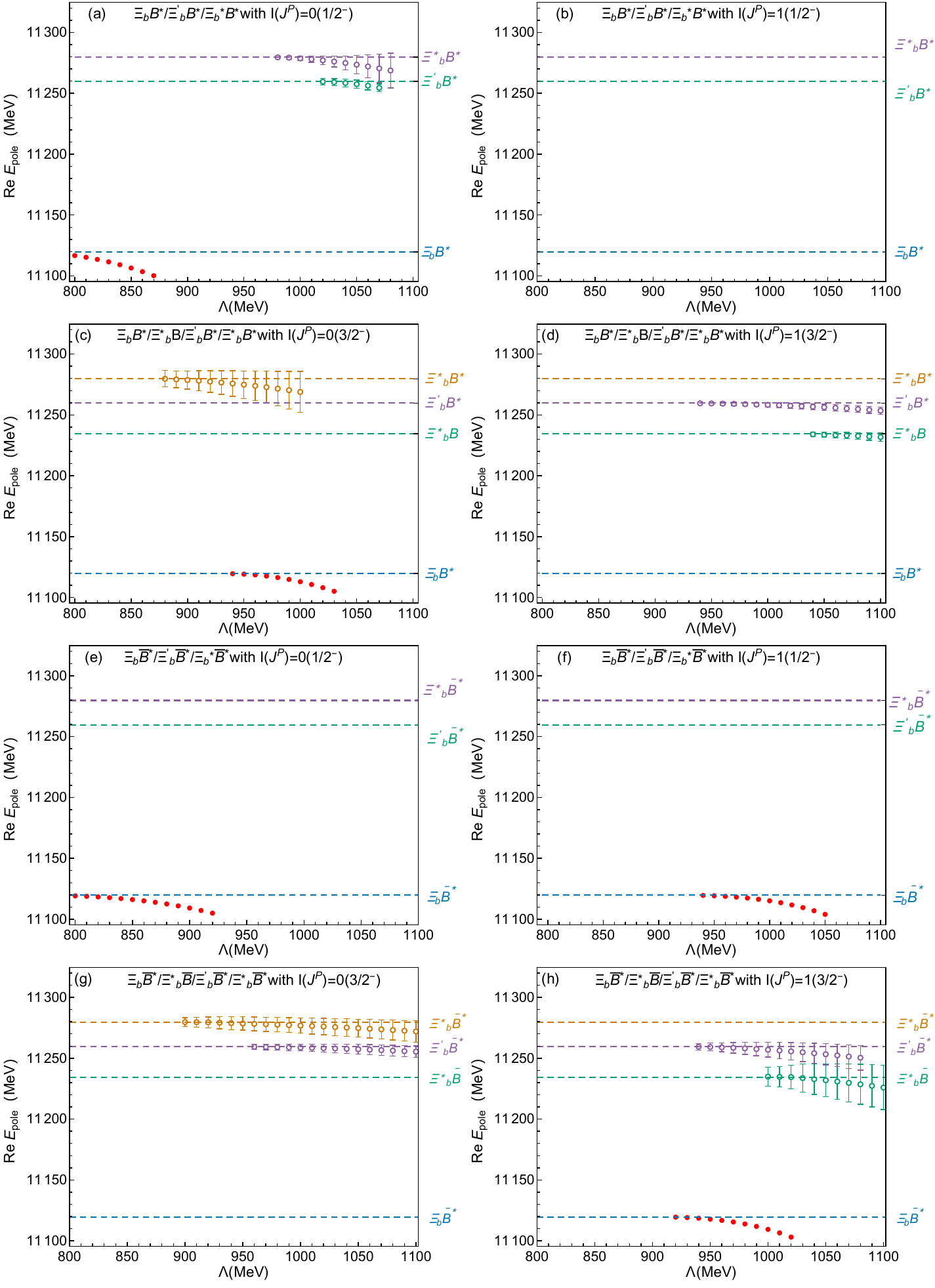}
    \setlength{\abovecaptionskip}{-3pt}
\caption{
Pole masses versus $\Lambda$ in the hidden-bottom $\Xi_b^{(\ast,\prime)}B^{(\ast)}$ (a)--(d) and double-bottom $\Xi_b^{(\ast,\prime)}\bar{B}^{(\ast)}$ (e)--(h) systems.
Within each group, the panels correspond to $I(J^P)=0(1/2^-),\,1(1/2^-),\,0(3/2^-),\,1(3/2^-)$, in order. 
Filled red and open circles denote bound states and resonances, respectively. 
Each vertical bar has a total length of 2$\Gamma$, where $\Gamma$ is the resonance width. 
Dashed lines mark the thresholds. 
}
    \label{mass}
\end{figure*}

The pole trajectories are shown in Fig.~\ref{mass}.
Table~\ref{total} summarizes the ranges of the calculated
masses, widths, and root-mean-square radii.

Fig.~\ref{mass} shows how the main pole positions evolve as the cutoff parameter $\Lambda$ is varied in both classes of systems.
For the hidden-bottom strange systems, we obtain continuous pole trajectories in the channels with $I(J^P) = 0(1/2^-)$, $0(3/2^-)$, and $1(3/2^-)$, whereas we find no physical pole satisfying the adopted criteria in the $1(1/2^-)$ channel. 
The trajectories in these three channels are consistent with the ranges of masses, widths, and $r_{\mathrm{RMS}}$ values in Table~\ref{total}.

\begin{figure}
    \centering
    \includegraphics[width=\linewidth]{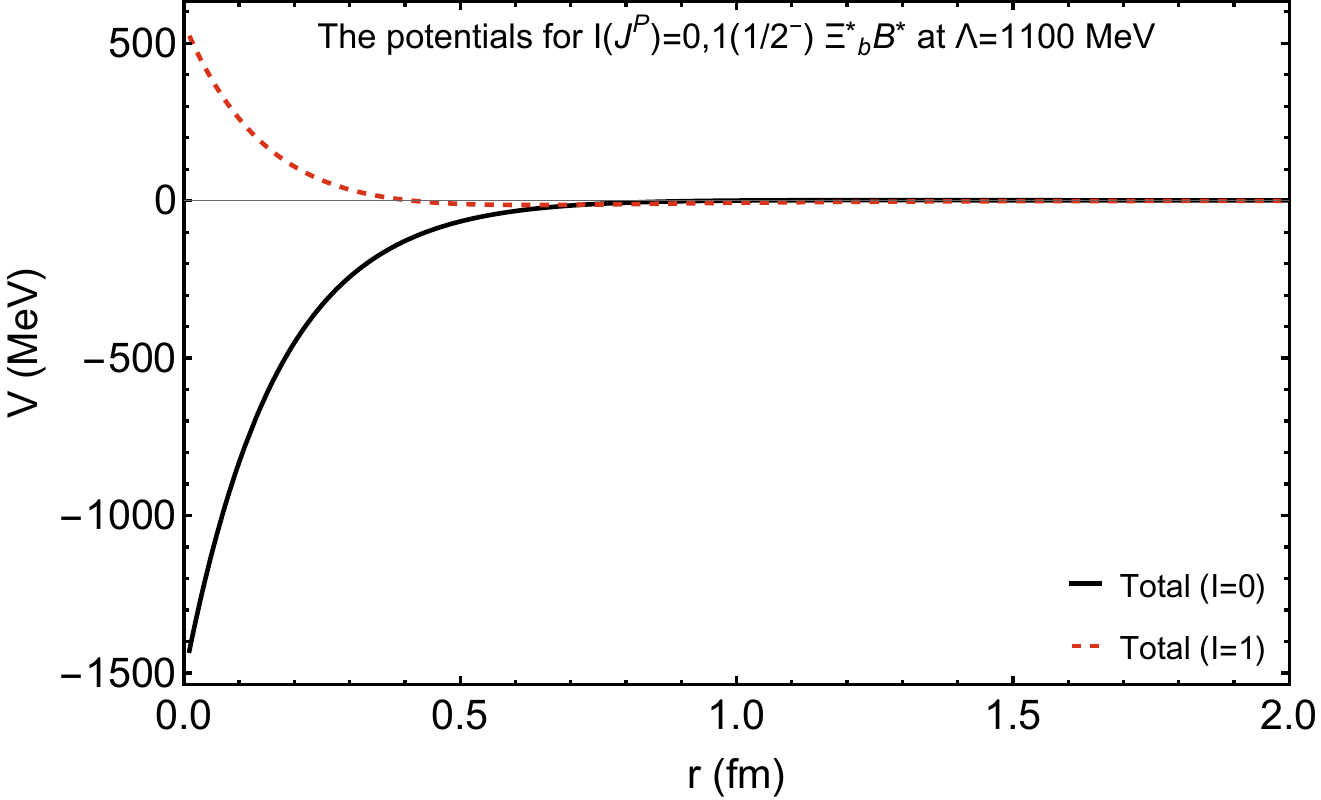}
    \setlength{\abovecaptionskip}{-5pt}
    \caption{Comparison of the total diagonal potentials in the hidden-bottom $\Xi_b^{*}B^{*}$ channel with $J^{P}=1/2^{-}$ at $\Lambda=1100~\mathrm{MeV}$. 
The black solid and red dashed
curves correspond to $I=0$ and $I=1$, respectively.}
    \label{vr1}
\end{figure}

The radial profiles of the effective potentials show that the $I=0$ channels in the hidden-bottom strange systems generally have stronger attraction at intermediate and short distances. 
In coupled systems containing $\Xi_bB^*$ and $\Xi_b^*B$, off-diagonal couplings further reshape the total potential. 
The net attraction in the $I=1$ channels is weaker overall, but whether resonances appear still depends on the specific quantum numbers and coupling to open channels. 
An isovector assignment therefore does not, by itself, imply the absence of poles.

\subsubsection{ $\Xi_b^{(*,\!')}B^{(*)}$ with $I(J^P)=0(1/2^-)$}

For the $\Xi_bB^*/\Xi_b^{\prime}B^*/\Xi_b^*B^*$ coupled system with $I(J^P) = 0(1/2^-)$, the numerical scan yields one subthreshold bound-state branch and two resonance branches.
Along the bound-state branch, the mass decreases from $11116.65~\mathrm{MeV}$ to $11100.17~\mathrm{MeV}$, while $r_{\mathrm{RMS}}$ decreases from $1.34~\mathrm{fm}$ to $1.00~\mathrm{fm}$.
The first resonance branch lies near the $\Xi_b^*B^*$ threshold. 
Its complex energy evolves from $(11279.51-0.35i)~\mathrm{MeV}$ to $(11268.71-7.15i)~\mathrm{MeV}$, corresponding to $\Gamma = 0.70\text{--}14.30~\mathrm{MeV}$. 
Its complex root-mean-square radius changes from $(3.91+4.52i)~\mathrm{fm}$ to $(1.21+1.40i)~\mathrm{fm}$.
The second resonance branch is dominated by the $\Xi_b^{\prime}B^*$ channel. 
Its complex energy evolves from $(11259.50-1.38i)~\mathrm{MeV}$ to $(11254.47-1.59i)~\mathrm{MeV}$, corresponding to $\Gamma = 2.76\text{--}3.18~\mathrm{MeV}$.
Its complex radius changes from $(3.67+4.24i)~\mathrm{fm}$ to $(1.00+1.16i)~\mathrm{fm}$.
All three branches can be regarded as near-threshold pole candidates.

Fig.~\ref{vr1} compares the total diagonal $S$-wave potentials in the hidden-bottom $\Xi_b^{*}B^{*}$ channel with $J^{P}=1/2^{-}$ for $I=0$ and $I=1$ at $\Lambda=1100~\mathrm{MeV}$. 
The same coupling constants and regularization prescription are used in both cases. 
At short distances, the isoscalar potential is strongly attractive, whereas the isovector potential exhibits a repulsive core.

This contrast arises from the isospin dependence of the $\pi$-and $\rho$-exchange contributions, whose isospin factor changes from $-3$ for $I=0$ to $+1$ for $I=1$. 
The $\sigma$-, $\eta$-, and $\omega$-exchange contributions remain identical in the two isospin sectors. 
The resulting total potentials therefore differ markedly at short distances.
As the separation increases, the isovector potential develops an attractive region, while the isoscalar potential becomes weakly repulsive; both potentials eventually approach zero.

These curves illustrate the isospin dependence of a single diagonal $S$-wave matrix element. 
The existence of bound states or resonances must be established through the full coupled-channel calculation, including off-diagonal interactions and the relevant channel thresholds.
\subsubsection{ $\Xi_b^{(*,\!')}B^{(*)}$ with $I(J^P)=1(1/2^-)$}

For the isovector $\Xi_b B^*/\allowbreak \Xi_b^{\prime}B^*/\allowbreak \Xi_b^*B^*$ coupled system with $I(J^P) = 1(1/2^-)$, we find neither a subthreshold bound state nor a near-threshold resonance pole satisfying the stability criteria within the cutoff range considered.

In this $I=1$ channel, the isospin factor changes the balance between the $\rho$- and $\pi$-exchange terms and the other contributions relative to the $I(J^P) = 0(1/2^-)$ channel. 
Coupled-channel effects do not supply enough additional attraction.

\subsubsection{ $\Xi_b^{(*,\!')}B^{(*)}$ with $I(J^P)=0(3/2^-)$}
The isoscalar $I(J^P) = 0(3/2^-)$ channel contains one bound-state branch and one resonance branch. 
Along the bound-state branch, the mass decreases from $11119.61~\mathrm{MeV}$ to $11105.15~\mathrm{MeV}$, while $r_{\mathrm{RMS}}$ decreases from $4.06~\mathrm{fm}$ to $1.01~\mathrm{fm}$ over the cutoff range $\Lambda = 940\text{--}1030~\mathrm{MeV}$.
The resonance associated with $\Xi_b^*B^*$ is obtained for $\Lambda = 880\text{--}1000~\mathrm{MeV}$.
Its complex energy evolves from $(11279.67-3.36i)~\mathrm{MeV}$ to $(11268.88-8.44i)~\mathrm{MeV}$, corresponding to $\Gamma = 6.72\text{--}16.88~\mathrm{MeV}$.
Its complex radius changes from $(3.37+1.95i)~\mathrm{fm}$ to $(1.19+0.69i)~\mathrm{fm}$.

The stronger net attraction in the isoscalar configuration provides a dynamical basis for the formation of near-threshold pole branches.
Specifically, $\sigma$ exchange provides the dominant intermediate-range attraction, and $\rho$ exchange further enhances the net attraction in this isospin configuration, whereas repulsive $\omega$ exchange partially offsets this attraction.
For the $J^P = 3/2^-$ coupled system, the off-diagonal and tensor interactions generated by $\pi$ and $\eta$ exchange help enhance mixing between channels with different thresholds.
This mixing may allow structures dominated by higher-threshold closed channels to form near-threshold resonance poles with finite widths in the complex energy plane through coupling to lower-threshold open channels. 
The resonance pole in this channel therefore arises from the interplay of meson-exchange contributions and coupled-channel dynamics, rather than from a single-channel potential well alone.

At the shallow-binding end of the bound-state branch, the state is more spatially extended.
As $\Lambda$ increases, both the bound state and the resonance become markedly more localized, while the resonance width increases. 
Both branches can be retained as pole candidates.

\subsubsection{ $\Xi_b^{(*,\!')}B^{(*)}$ with $I(J^P)=1(3/2^-)$}

In the $I(J^P) = 1(3/2^-)$ channel, we obtain two continuous near-threshold resonance branches at relatively large cutoff values.
The first branch is dominated by $\Xi_b^{\prime}B^*$.
Its complex energy evolves from $(11259.51-0.33i)~\mathrm{MeV}$ to $(11253.50-1.49i)~\mathrm{MeV}$, corresponding to $\Gamma = 0.66\text{--}2.98~\mathrm{MeV}$.
Its complex root-mean-square radius evolves from $(4.00+2.31i)~\mathrm{fm}$ to $(1.02+0.59i)~\mathrm{fm}$.
The second branch is dominated by $\Xi_b^*B$.
Its complex energy evolves from $(11234.05-0.92i)~\mathrm{MeV}$ to $(11231.80-1.64i)~\mathrm{MeV}$, corresponding to $\Gamma = 1.84\text{--}3.28~\mathrm{MeV}$.
Its complex root-mean-square radius evolves from $(3.37+1.95i)~\mathrm{fm}$ to $(1.49+0.86i)~\mathrm{fm}$.
The finite widths and channel compositions of both branches support their interpretation as near-threshold resonance candidates arising from coupling between higher-threshold closed channels and lower-threshold open channels.

The full coupled-channel calculation yields no
subthreshold bound state in this channel within the parameter range considered. 
Two narrow resonance poles are nevertheless obtained in the complex energy plane.
These resonances may be regarded as tentative hadronic molecular candidates within the adopted model.

Table~\ref{hidden_components} summarizes the channel components of representative bound states and resonances in the hidden-bottom strange systems. 
For each hadronic channel, the contributions from all retained $S$- and $D$-wave components are summed. 
All these states are dominated by $S$-wave components. 
For resonances, the tabulated values represent the real parts of the normalized channel components obtained using the $c$-product and should not be interpreted as ordinary probabilities.
\begin{table}[t]    
\centering
\caption{Channel components (in percent) of representative
bound states and resonances in the hidden-bottom strange
systems. }
\label{hidden_components}
\begin{tabular}{ccrrrr}
\hline\hline
$I(J^P)$ & State
& $\Xi_b B^*$
& $\Xi_b^* B$
& $\Xi'_b B^*$
& $\Xi_b^* B^*$ \\
\hline
$0(1/2^-)$ & Bound
& \textbf{92.37} & -- & 5.18 & 2.45 \\
& Res. 1
& 0.59 & -- & 0.89 & \textbf{98.52} \\
& Res. 2
& 0.94 & -- & \textbf{95.99} & 3.07 \\
\hline
$1(1/2^-)$ & --
& \multicolumn{4}{c}{No candidate pole} \\
\hline
$0(3/2^-)$ & Bound
& \textbf{92.66} & 2.24 & 1.78 & 3.32 \\
& Res.
& 3.21 & 9.45 & 8.46 & \textbf{78.88} \\
\hline
$1(3/2^-)$ & Res. 1
& 0.38 & 1.27 & \textbf{93.74} & 4.61 \\
& Res. 2
& 0.41 & \textbf{96.27} & 0.97 & 2.35 \\
\hline\hline
\end{tabular}
\end{table}

\subsection{Double-bottom $\Xi_b^*\bar B$/$\Xi_b\bar B^*$/$\Xi_b'\bar B^*$/$\Xi_b^{*}\bar{B}^{*}$ systems
}

Building on our analysis of the hidden-bottom strange $\Xi_b^{(\ast,\prime)}B^{(\ast)}$ systems, we investigate the double-bottom strange $\Xi_b^{(\ast,\prime)}\bar{B}^{(\ast)}$ systems.
Each of the latter systems consists of a $\Xi_b^{(\ast,\prime)}$ baryon and a $\bar{B}^{(\ast)}$ meson, with one bottom quark in each constituent. 
These systems therefore belong to the double-bottom strange pentaquark sector and have a heavy-flavor structure different from that of the hidden-bottom strange systems. 
Although both classes of systems can be analyzed quantitatively within a common one-boson-exchange (OBE) framework, their microscopic interpretations and experimental search strategies differ markedly.

For the double-bottom strange $\Xi_b^{(\ast,\prime)}\bar{B}^{(\ast)}$ systems, we systematically investigate the four sectors with $I(J^P) = 0(1/2^-)$, $1(1/2^-)$, $0(3/2^-)$, and $1(3/2^-)$.
The four main hadronic channels included in the coupled-channel calculations are $\Xi_b^{*}\bar{B}/\Xi_b\bar{B}^{*}/\Xi_b^{\prime}\bar{B}^{*}/\Xi_b^{*}\bar{B}^{*}$.

The dynamics of state formation are not identical in the double-bottom $\Xi_b^{(\ast,\prime)}\bar{B}^{(\ast)}$ systems and the hidden-bottom $\Xi_b^{(\ast,\prime)}B^{(\ast)}$ systems.
Although the two classes have similar baryon--meson coupled-channel structures, the light-flavor degrees of freedom in the mesons are related by particle--antiparticle conjugation.
In particular, $\bar{B}^{(\ast)}$ contains a light antiquark $\bar q$, whereas $B^{(\ast)}$ contains a light quark $q$.
With consistent conventions for the interaction vertices and isospin states, conjugating the heavy meson relates the two potentials for exchange of meson $i$ through
\begin{equation}
V_i^{A\bar{B}}(r)=G_i\,V_i^{AB}(r),
\qquad G_i=\pm1,
\label{eq:g_parity_potential}
\end{equation}
where $AB$ and $A\bar{B}$ denote the hidden-bottom
$\Xi_b^{(\ast,\prime)}B^{(\ast)}$ and double-bottom
$\Xi_b^{(\ast,\prime)}\bar{B}^{(\ast)}$ systems, respectively.
Here, $G_i$ is the corresponding $G$-parity phase factor.
We apply this relation separately to the $\sigma$, $\pi$,
$\eta$, $\rho$, and $\omega$ exchange contributions and then sum the resulting terms to construct the full coupled-channel potential matrix.

An analysis of the effective potentials and the ordering of the hadronic thresholds shows that $\sigma$ exchange generally provides intermediate-range attraction.
The $\rho$ and $\omega$ exchanges jointly regulate the total effective potential.
The isospin factor in the $\rho$-exchange term produces pronounced differences between isospin channels.
The $\pi$ and $\eta$ exchanges also have an important influence on off-diagonal couplings involving the $\Xi_b^{\prime}\bar{B}^{*}$ channel.
Assessing bound-state formation requires a systematic analysis that includes coupled-channel dynamics; the depth of a single-channel potential well alone is insufficient.

\subsubsection{$\Xi_b^{(*,\prime)}\bar{B}^{(*)}$ with $I(J^P)=0(1/2^-)$}

For the $\Xi_b\bar{B}^{*}/\allowbreak \Xi_b^{\prime}\bar{B}^{*}/\allowbreak \Xi_b^{*}\bar{B}^{*}$ coupled system with $I(J^P) = 0(1/2^-)$, our numerical calculations yield a bound-state branch below the lowest retained threshold over the cutoff range $\Lambda = 800\sim870~\mathrm{MeV}$.
As $\Lambda$ increases, the bound-state mass gradually decreases from $11119.17~\mathrm{MeV}$ to $11113.89~\mathrm{MeV}$, while its root-mean-square radius $r_{\mathrm{RMS}}$ decreases from $2.74~\mathrm{fm}$ to $1.00~\mathrm{fm}$.
Within the parameter range considered, these trends in the mass and radius indicate that the effective attraction strengthens as $\Lambda$ increases. 
The bound-state pole therefore shifts to lower energies, and the state becomes more spatially localized.
For this bound-state branch, the candidate summary in Table~\ref{total} retains the segment
$\Lambda=800$--$870~\mathrm{MeV}$.
The additional calculated points at
$\Lambda=880$--$920~\mathrm{MeV}$ are shown in Fig.~1(e) to illustrate the continuation of the branch.
These points have $r_{\mathrm{RMS}}<1~\mathrm{fm}$ and are excluded from the summary to restrict this branch to spatially extended molecular candidates.

Within the current OBE model and the cutoff range considered, our results support interpreting the state associated with the subthreshold pole in the $\Xi_b\bar{B}^{*}/\allowbreak \Xi_b^{\prime}\bar{B}^{*}/\allowbreak \Xi_b^{*}\bar{B}^{*}$ coupled system with $I(J^P)=0(1/2^-)$ as a candidate double-bottom hadronic molecule.

\subsubsection{$\Xi_b^{(*,\prime)}\bar{B}^{(*)}$ with $I(J^P)=1(1/2^-)$}

For the $\Xi_b\bar{B}^{*}/\allowbreak \Xi_b^{\prime}\bar{B}^{*}/\allowbreak \Xi_b^{*}\bar{B}^{*}$ coupled system with $I(J^P)=1(1/2^-)$, we obtain numerically stable subthreshold bound-state solutions over the cutoff range $\Lambda=940\sim1040~\mathrm{MeV}$.
As $\Lambda$ increases, the bound-state mass gradually decreases from $11119.53~\mathrm{MeV}$ to $11113.55~\mathrm{MeV}$, while the root-mean-square radius $r_{\mathrm{RMS}}$ decreases from $3.62~\mathrm{fm}$ to $1.03~\mathrm{fm}$.

The solution appears only at relatively high cutoff values, indicating that state formation in this $I=1$ channel relies more strongly on enhanced short-range interactions.
Although the particle--antiparticle transformation changes the relative signs of some exchange contributions, a larger $\Lambda$ is still required to generate sufficient attraction. 
Within the current OBE model and the parameter range considered, we therefore interpret this pole as a candidate molecular bound state.

\subsubsection{$\Xi_b^{(*,\prime)}\bar{B}^{(*)}$ with $I(J^P)=0(3/2^-)$}
\begin{figure}
    \centering
    \includegraphics[width=1\linewidth]{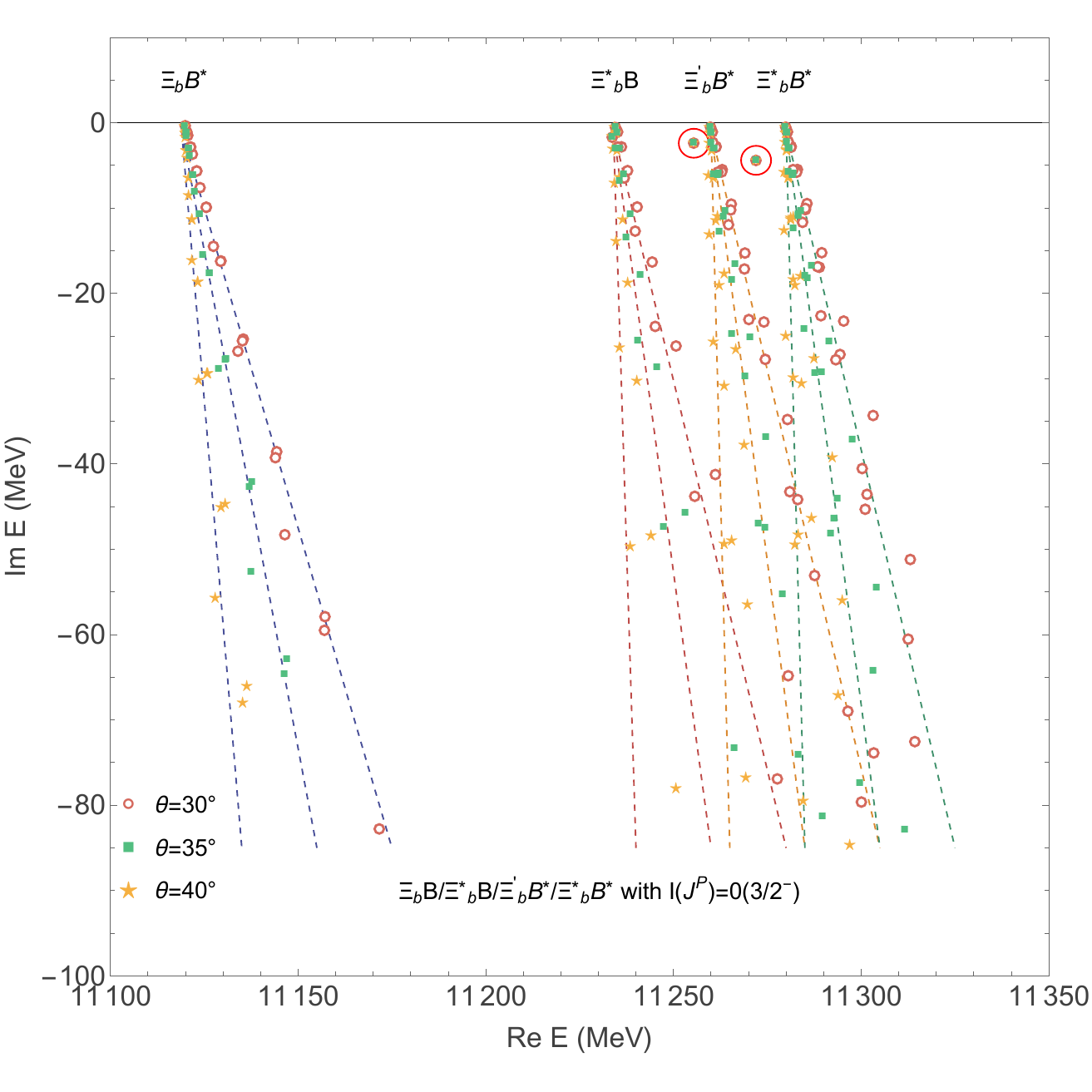}
\setlength{\abovecaptionskip}{-15pt}
   \caption{Complex-scaled eigenvalue distributions of the double-bottom
$\Xi_b\bar{B}^*/\Xi_b^*\bar{B}/
\Xi_b^{\prime}\bar{B}^*/\Xi_b^*\bar{B}^*$
coupled system with $I(J^P)=0(3/2^-)$ at $\Lambda=1100~\mathrm{MeV}$.
Open circles, squares, and stars correspond to $\theta=30^\circ$, $35^\circ$, and $40^\circ$, respectively.
The dashed lines indicate the continuum directions emanating from the channel thresholds. 
The horizontal and vertical coordinates give the real and imaginary parts of the eigenenergy, respectively.
The candidate resonance poles, highlighted by the large red circles, remain approximately stable as $\theta$ varies.}
    \label{complex}
\end{figure}

As shown in Fig.~\ref{complex}, the resonance poles persist when the complex-scaling angle $\theta$ is varied.
For the higher-spin $\Xi_b\bar{B}^{*}/\allowbreak \Xi_b^{*}\bar{B}/\allowbreak \Xi_b^{\prime}\bar{B}^{*}/\allowbreak \Xi_b^{*}\bar{B}^{*}$ coupled system with $I(J^P)=0(3/2^-)$, we obtain two resonance branches dominated by $\Xi_b^{*}\bar{B}^{*}$ and $\Xi_b^{\prime}\bar{B}^{*}$, respectively, within the cutoff range considered. 
For each pole, the real part of the energy lies below the threshold of its dominant channel but above at least one other retained threshold. 
In the convention $E_{\mathrm{pole}}=E_r-i\Gamma/2$, their complex energies evolve from $(11279.66-1.85i)~\mathrm{MeV}$ to $(11271.97-4.41i)~\mathrm{MeV}$ and from $(11259.40-1.11i)~\mathrm{MeV}$ to $(11255.39-2.38i)~\mathrm{MeV}$, respectively, as $\Lambda$ increases.
The corresponding complex root-mean-square radii $r_{\mathrm{RMS}}$ change from $(4.02+2.32i)~\mathrm{fm}$ to $(1.15+0.66i)~\mathrm{fm}$ and from $(3.90+2.25i)~\mathrm{fm}$ to $(1.46+0.85i)~\mathrm{fm}$, respectively.
These poles can therefore acquire widths through coupling to lower open channels even when their dominant channels are closed.
These structures may be considered molecular candidates.

\begin{figure}
    \centering
\includegraphics[width=1.16\linewidth]{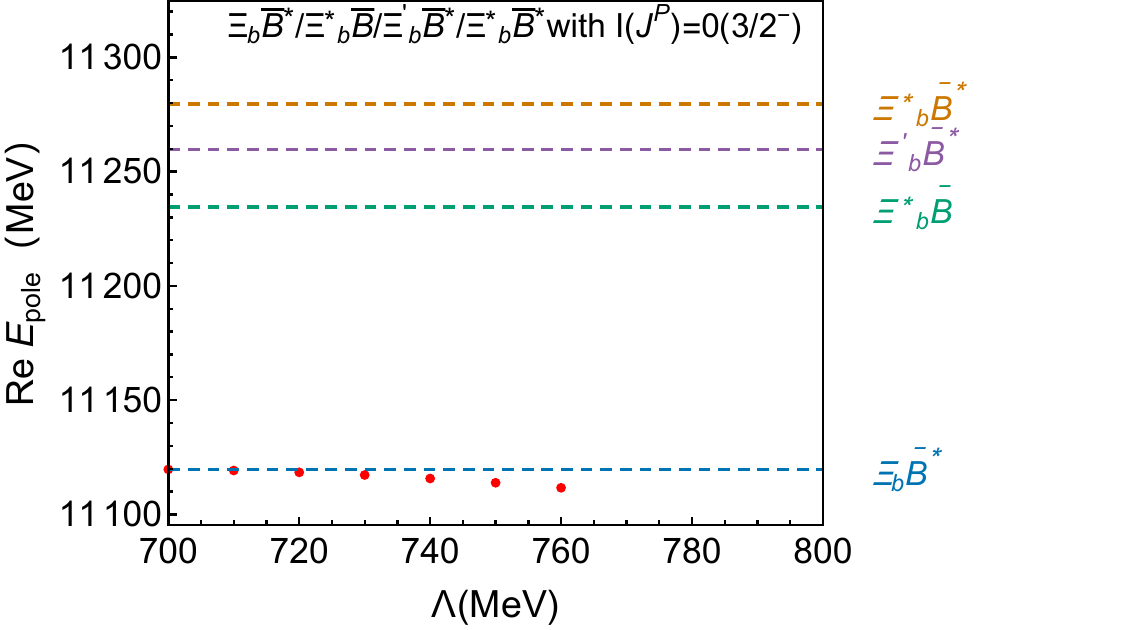}

    \setlength{\abovecaptionskip}{-5pt}
  \caption{ 
Same as in Fig.~\ref{mass}, but for supplementary cutoff scan over $\Lambda=0.7\text{--}0.8~\mathrm{GeV}$, and only for the double-bottom $\Xi_b^{(\ast,\prime)}\bar{B}^{(\ast)}$ coupled system with $I(J^P)=0(3/2^-)$. 
}
    \label{complement}
\end{figure}

To compare the conditions for bound-state formation in different isospin channels, we supplement the main scan over $\Lambda=0.8\text{--}1.1~\mathrm{GeV}$ with a scan at lower cutoff values.
As shown in Fig.~\ref{complement}, bound-state solutions are already obtained for the $\Xi_b^{(\ast,\prime)}\bar{B}^{(\ast)}$ coupled system with $I(J^P)=0(3/2^-)$ at $\Lambda<0.8~\mathrm{GeV}$.
Compared with the corresponding $I=1$ channel, the isoscalar channel supports binding at lower cutoff values.
This comparison indicates more favorable conditions for binding in the isoscalar channel within the current OBE model, with the adopted coupling parameters and the same bound-state identification criteria.
The results at $\Lambda<0.8~\mathrm{GeV}$ constitute a supplementary analysis outside the main scan range and primarily illustrate differences in binding conditions between isospin channels.
As $\Lambda$ increases into the main scan range, this bound-state branch becomes more deeply bound and spatially compact. 
It is therefore omitted from Table~\ref{total}, which focuses on shallow bound states and near-threshold resonance candidates. 
A spatial scale of about $1~\mathrm{fm}$ is used as a qualitative indicator
of short-range sensitivity. 
For resonances, the complex radius is treated only as a structural indicator; poles approaching this scale are retained as tentative candidates with stronger model dependence. 
The main numerical analysis and candidate summary remain restricted to $\Lambda=0.8\text{--}1.1~\mathrm{GeV}$.

\subsubsection{$\Xi_b^{(*,\prime)}\bar{B}^{(*)}$ with $I(J^P)=1(3/2^-)$}

In the isovector channel with $I(J^P)=1(3/2^-)$, we obtain two resonance branches and one subthreshold bound-state branch.
The first resonance is dominated by $\Xi_b^{\prime}\bar{B}^{*}$ and the second by $\Xi_b^{*}\bar{B}$.
As $\Lambda$ increases, their complex energies evolve from $(11259.48-1.38i)~\mathrm{MeV}$ to $(11250.41-5.09i)~\mathrm{MeV}$ and from $(11234.88-3.35i)~\mathrm{MeV}$ to $(11225.95-9.06i)~\mathrm{MeV}$, respectively.
The corresponding widths are $2.76\text{--}10.18~\mathrm{MeV}$ and $6.70\text{--}18.12~\mathrm{MeV}$, respectively.
Their complex root-mean-square radii change from $(3.78+2.18i)~\mathrm{fm}$ to $(0.96+0.56i)~\mathrm{fm}$ and from $(3.61+2.08i)~\mathrm{fm}$ to $(0.99+0.57i)~\mathrm{fm}$, respectively.
The bound-state mass decreases from $11119.49~\mathrm{MeV}$ to $11113.89~\mathrm{MeV}$, while its root-mean-square radius $r_{\mathrm{RMS}}$ decreases from $3.49~\mathrm{fm}$ to $1.05~\mathrm{fm}$.

The width of the second resonance increases relatively rapidly, and the real parts of the complex radii of both resonances approach $1~\mathrm{fm}$ at the upper end of the $\Lambda$ scan.
We therefore regard them as near-threshold resonance candidates with relatively strong model dependence.
The bound state is more spatially extended at the shallow-binding end of its branch.
Together with the bound-state solutions in the $I(J^P)=1(1/2^-)$ channel, these results show that the double-bottom systems studied here can support states with $I=1$.
Their isospin dependence reflects the combined effects of $G$-parity phases, threshold ordering, and channel coupling.
The states obtained in this channel may therefore be considered molecular candidates.

Table~\ref{double_components} summarizes the channel components of representative bound states and resonances in the double-bottom strange systems. 
For each hadronic channel, the contributions from all retained $S$- and $D$-wave components are summed. 
All these states are dominated by $S$-wave components. 
For resonances, the tabulated values represent the real parts of the normalized channel components obtained using the $c$-product and should not be interpreted as ordinary probabilities.
\begin{table}[!b]
\centering
\caption{
Same as Table \ref{hidden_components}, but for the double-bottom strange systems. 
}
\label{double_components}
\begin{tabular}{ccrrrr}
\hline\hline
$I(J^P)$ & State
& $\Xi_b \bar{B}^*$
& $\Xi_b^* \bar{B}$
& $\Xi'_b \bar{B}^*$
& $\Xi_b^* \bar{B}^*$ \\
\hline
$0(1/2^-)$ & Bound
& \textbf{97.18} & -- & 1.88 & 0.94 \\
\hline
$1(1/2^-)$ & Bound
& \textbf{98.76} & -- & 0.73 & 0.51 \\
\hline
$0(3/2^-)$ & Res. 1
& 1.68 & 4.59 & 3.71 & \textbf{90.02} \\
& Res. 2
& 0.42 & 1.79 & \textbf{94.99} & 2.80 \\
\hline
$1(3/2^-)$ & Bound
& \textbf{99.27} & 0.30 & 0.12 & 0.31 \\
& Res. 1
& 1.29 & 1.36 & \textbf{93.01} & 4.34 \\
& Res. 2
& 1.11 & \textbf{95.56} & 1.16 & 2.17 \\
\hline\hline
\end{tabular}
\end{table}

\subsection{Single-channel $S$-wave calculations for $J^P=5/2^-$}
\begin{figure*}[!t]
    \centering
    \includegraphics[width=\linewidth]{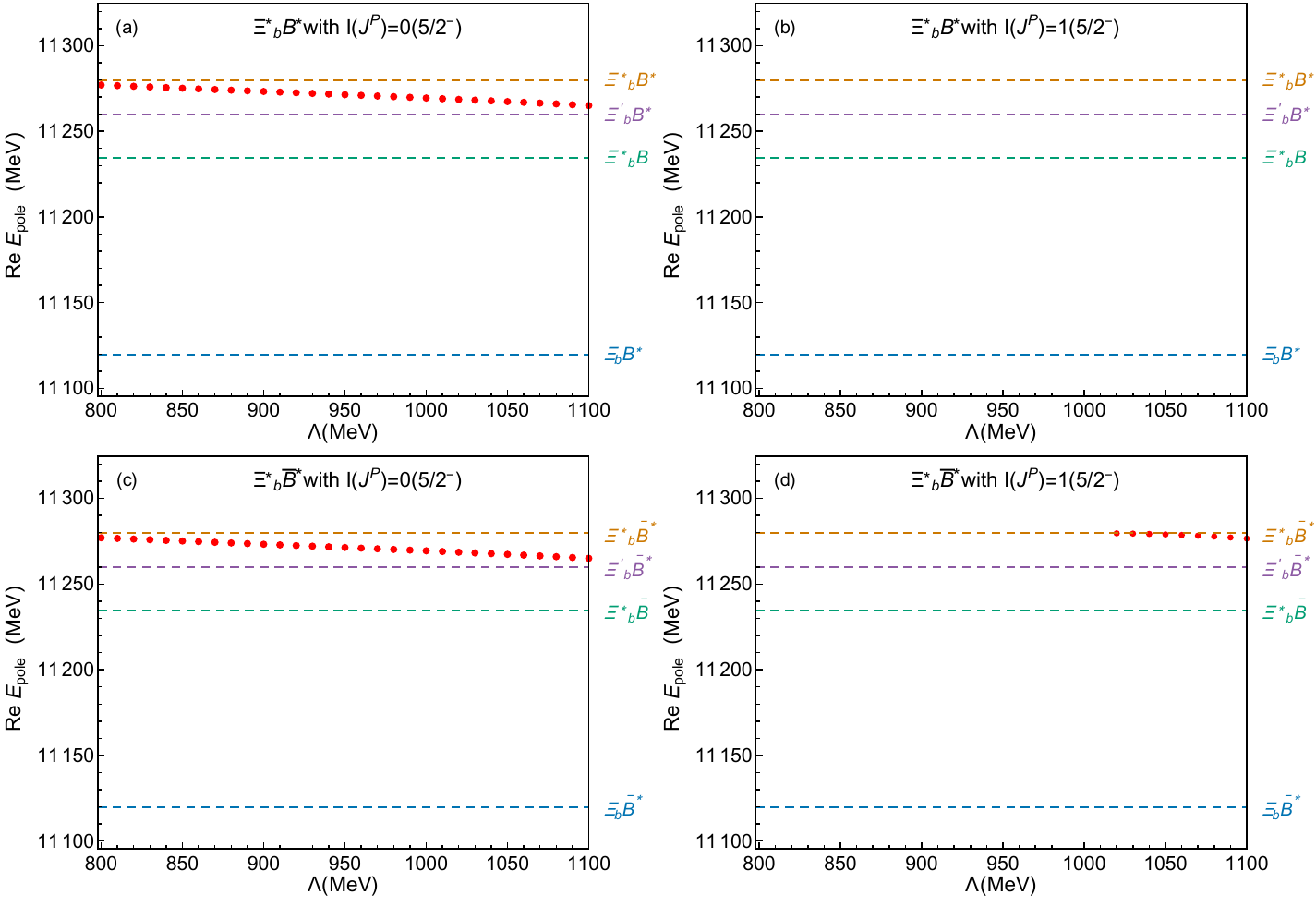}
\setlength{\abovecaptionskip}{-14pt}
  \caption{
Same as in Fig.~\ref{mass}, but for bound-state masses obtained in single-channel $S$-wave calculations with $J^P=5/2^-$: 
(a) hidden-bottom $\Xi_b^*B^*$ with $I=0$, 
(b) hidden-bottom $\Xi_b^*B^*$ with $I=1$, 
(c) double-bottom $\Xi_b^*\bar{B}^*$ with $I=0$, 
and (d) double-bottom $\Xi_b^*\bar{B}^*$ with $I=1$. 
Only the ${}^{6}S_{5/2}$ component is retained in each calculation.
No bound-state solution is obtained in panel (b) over the plotted cutoff range.
}
    \label{single}
\end{figure*}

For $J^P=5/2^-$, we perform separate single-channel calculations for the hidden-bottom $\Xi_b^*B^*$ and double-bottom $\Xi_b^*\bar{B}^*$ systems, retaining only the ${}^{6}S_{5/2}$ component in each case.
The $D$-wave components listed for $J^P=5/2^-$ in Table~\ref{channels} are not included in these numerical calculations. 
Within this $S$-wave truncation, each sector contains only one hadron channel among the combinations considered here. 
The resulting masses are shown in Fig.~\ref{single}, and the bound-state solutions are understood within this single-channel $S$-wave approximation.
\subsubsection{ $\Xi_b^{*}B^{*}$ with $I(J^P)=0(5/2^-)$}
For the hidden-bottom system with $I(J^P)=0(5/2^-)$, we obtain a subthreshold bound-state branch in a single-channel calculation.
As $\Lambda$ increases, the bound-state mass decreases from $11277.00~\mathrm{MeV}$ to $11271.00~\mathrm{MeV}$, while its root-mean-square radius $r_{\mathrm{RMS}}$ decreases from $1.55~\mathrm{fm}$ to $1.01~\mathrm{fm}$.
This solution already appears at relatively small $\Lambda$ and can be considered a bound-state candidate within this single-channel treatment.
\subsubsection{ $\Xi_b^{*}B^{*}$ with $I(J^P)=1(5/2^-)$}
For the hidden-bottom system with $I(J^P)=1(5/2^-)$, we find no bound-state pole in the single-channel calculation within the current parameter window, indicating insufficient net attraction to support binding.
\subsubsection{$\Xi_b^{*}\bar{B}^{*}$ with $I(J^P)=0(5/2^-)$}
For the double-bottom $\Xi_b^{*}\bar{B}^{*}$ system with $I(J^P)=0(5/2^-)$, we obtain a family of numerically stable subthreshold bound-state solutions within the adopted cutoff range. 
Within the adopted single-channel ${}^{6}S_{5/2}$ truncation, couplings to other partial waves and hadronic channels are not included.
As $\Lambda$ increases, the bound-state mass gradually decreases from $11277.01~\mathrm{MeV}$ to $11270.58~\mathrm{MeV}$, while its root-mean-square radius $r_{\mathrm{RMS}}$ decreases from $1.55~\mathrm{fm}$ to $0.99~\mathrm{fm}$.
These bound-state properties are consistent with a hadronic molecular interpretation.
\subsubsection{$\Xi_b^{*}\bar{B}^{*}$ with $I(J^P)=1(5/2^-)$}
For the double-bottom system with $I(J^P)=1(5/2^-)$, single-channel calculations yield a family of subthreshold bound-state solutions at higher cutoff values than in the corresponding isoscalar channel.
As $\Lambda$ increases, the bound-state mass decreases from $11279.61~\mathrm{MeV}$ to $11276.54~\mathrm{MeV}$, while its root-mean-square radius $r_{\mathrm{RMS}}$ rapidly decreases from $3.98~\mathrm{fm}$ to $1.42~\mathrm{fm}$.
The change in the isospin factor weakens the net attraction provided by the relevant exchange terms, so a higher cutoff is required to support binding. 
The resulting state can be considered a bound-state candidate.

\section{Summary of Candidate States and Possible Decay Modes}
\label{sec:summary}

\begin{table*}[!t]
\vspace*{8mm}
\centering
\caption{Predicted molecular candidates in the $\Xi_b^{(*,\prime)}\bar{B}^{(*)}$ and $\Xi_b^{(*,\prime)}B^{(*)}$ systems within the cutoff range $\Lambda=800\text{--}1100~\mathrm{MeV}$, together with their possible decay modes.
}
\label{total}

\resizebox{\textwidth}{!}{%
\begin{tabular}{ccccccc}

\hline\hline

\multicolumn{2}{c}{$I(J^{P})$}
& mass (MeV)
& width (MeV)
& $r_{\mathrm{RMS}}$ (fm)
& candidate assessment
& possible decay channels \\

\hline


\multirow{3}{*}{$0(\frac{1}{2}^{-})$}
& \multirow{3}{*}{$\Xi_bB^*/\Xi_b^{\prime}B^*/\Xi_b^*B^*$}
& $11116.65\sim11100.17$
& ---
& $1.34\sim1.00$
& $\checkmark$
& $\eta_b(nS)\Lambda/\Upsilon(nS)\Lambda/
   B_s^{(*)}\Lambda_b/\Xi_bB$ \\

&
& $11279.51\sim11268.71$
& $0.70\sim14.30$
& $3.91+4.52i\sim1.21+1.40i$
& $\checkmark$
& $\eta_b(nS)\Lambda/\Upsilon(nS)\Lambda/
   B_s^{(*)}\Lambda_b/\Xi_bB^{(*)}$ \\

&
& $11259.50\sim11254.47$
& $2.76\sim3.18$
& $3.67+4.24i\sim1.00+1.16i$
& $\checkmark$
& $\eta_b(nS)\Lambda/\Upsilon(nS)\Lambda/
   B_s^{(*)}\Lambda_b/\Xi_bB^{(*)}$ \\

\hline


$1(\frac{1}{2}^{-})$
& $\Xi_bB^*/\Xi_b^{\prime}B^*/\Xi_b^*B^*$
& ---
& ---
& ---
& $\times$
& --- \\

\hline


\multirow{2}{*}{$0(\frac{3}{2}^{-})$}
& \multirow{2}{*}{$\Xi_bB^*/\Xi_b^*B/\Xi_b^{\prime}B^*/\Xi_b^*B^*$}
& $11279.67\sim11268.88$
& $6.72\sim16.88$
& $3.37+1.95i\sim1.19+0.69i$
& $\checkmark$
& $\eta_b(nS)\Lambda/\Upsilon(nS)\Lambda/
   B_s^{(*)}\Lambda_b/\Xi_bB^{(*)}$ \\

&
& $11119.61\sim11105.15$
& ---
& $4.06\sim1.01$
& $\checkmark$
& $\eta_b(nS)\Lambda/\Upsilon(nS)\Lambda/
   B_s^{(*)}\Lambda_b/\Xi_bB$ \\

\hline


\multirow{2}{*}{$1(\frac{3}{2}^{-})$}
& \multirow{2}{*}{$\Xi_bB^*/\Xi_b^*B/\Xi_b^{\prime}B^*/\Xi_b^*B^*$}
& $11259.51\sim11253.50$
& $0.66\sim2.98$
& $4.00+2.31i\sim1.02+0.59i$
& $\checkmark$
& $\eta_b(nS)\Sigma/\Upsilon(nS)\Sigma/
   B_s^{(*)}\Sigma_b/\Xi_bB^{(*)}$ \\

&
& $11234.05\sim11231.80$
& $1.84\sim3.28$
& $3.37+1.95i\sim1.49+0.86i$
& $\checkmark$
& $\eta_b(nS)\Sigma/\Upsilon(nS)\Sigma/
   B_s^{(*)}\Sigma_b/\Xi_bB^{(*)}$ \\

\hline


$0(\frac{1}{2}^{-})$
& $\Xi_b\bar{B}^*/\Xi_b^{\prime}\bar{B}^*/\Xi_b^*\bar{B}^*$
& $11119.17\sim11113.89$
& ---
& $2.74\sim1.00$
& $\checkmark$
& $\Omega_{bb}^{(*)}\eta^{(\prime)}/
   \Omega_{bb}^{(*)}\omega/
   \Xi_{bb}^{(*)}\bar{K}^{(*)}/
   \Xi_b\bar{B}$ \\

\hline


$1(\frac{1}{2}^{-})$
& $\Xi_b\bar{B}^*/\Xi_b^{\prime}\bar{B}^*/\Xi_b^*\bar{B}^*$
& $11119.53\sim11113.55$
& ---
& $3.62\sim1.03$
& $\checkmark$
& $\Omega_{bb}^{(*)}\pi/
   \Omega_{bb}^{(*)}\rho/
   \Xi_{bb}^{(*)}\bar{K}^{(*)}/
   \Xi_b\bar{B}$ \\

\hline


\multirow{2}{*}{$0(\frac{3}{2}^{-})$}
& \multirow{2}{*}{$\Xi_b\bar{B}^*/\Xi_b^*\bar{B}/
                   \Xi_b^{\prime}\bar{B}^*/\Xi_b^*\bar{B}^*$}
& $11279.66\sim11271.97$
& $3.70\sim8.82$
& $4.02+2.32i\sim1.15+0.66i$
& $\checkmark$
& $\Omega_{bb}^{(*)}\eta^{(\prime)}/
   \Omega_{bb}^{(*)}\omega/
   \Xi_{bb}^{(*)}\bar{K}^{(*)}/
   \Xi_b^{(\prime,*)}\bar{B}^{(*)}$ \\

&
& $11259.40\sim11255.39$
& $2.22\sim4.76$
& $3.90+2.25i\sim1.46+0.85i$
& $\checkmark$
& $\Omega_{bb}^{(*)}\eta^{(\prime)}/
   \Omega_{bb}^{(*)}\omega/
   \Xi_{bb}^{(*)}\bar{K}^{(*)}/
   \Xi_b^{(\prime,*)}\bar{B}^{(*)}$ \\

\hline


\multirow{3}{*}{$1(\frac{3}{2}^{-})$}
& \multirow{3}{*}{$\Xi_b\bar{B}^*/\Xi_b^*\bar{B}/
                   \Xi_b^{\prime}\bar{B}^*/\Xi_b^*\bar{B}^*$}
& $11259.48\sim11250.41$
& $2.76\sim10.18$
& $3.78+2.18i\sim0.96+0.56i$
& $\checkmark$
& $\Omega_{bb}^{(*)}\pi/
   \Omega_{bb}^{(*)}\rho/
   \Xi_{bb}^{(*)}\bar{K}^{(*)}/
   \Xi_b^{(\prime,*)}\bar{B}^{(*)}$ \\

&
& $11234.88\sim11225.95$
& $6.70\sim18.12$
& $3.61+2.08i\sim0.99+0.57i$
& $\checkmark$
& $\Omega_{bb}^{(*)}\pi/
   \Omega_{bb}^{(*)}\rho/
   \Xi_{bb}^{(*)}\bar{K}^{(*)}/
   \Xi_b^{(\prime,*)}\bar{B}^{(*)}$ \\

&
& $11119.49\sim11113.89$
& ---
& $3.49\sim1.05$
& $\checkmark$
& $\Omega_{bb}^{(*)}\pi/
   \Omega_{bb}^{(*)}\rho/
   \Xi_{bb}^{(*)}\bar{K}^{(*)}/
   \Xi_b\bar{B}$ \\

\hline


$0(\frac{5}{2}^{-})$
& $\Xi_b^*B^*$
& $11277.00\sim11271.00$
& ---
& $1.55\sim1.01$
& $\checkmark$
& $\eta_b(nS)\Lambda/\Upsilon(nS)\Lambda/
   B_s^{(*)}\Lambda_b/\Xi_bB^{(*)}$ \\

\hline


$1(\frac{5}{2}^{-})$
& $\Xi_b^*B^*$
& ---
& ---
& ---
& $\times$
& --- \\

\hline


$0(\frac{5}{2}^{-})$
& $\Xi_b^*\bar{B}^*$
& $11277.01\sim11270.58$
& ---
& $1.55\sim0.99$
& $\checkmark$
& $\Omega_{bb}^{(*)}\eta^{(\prime)}/
   \Omega_{bb}^{(*)}\omega/
   \Xi_{bb}^{(*)}\bar{K}^{(*)}/
   \Xi_b^{(\prime,*)}\bar{B}^{(*)}$ \\

\hline


$1(\frac{5}{2}^{-})$
& $\Xi_b^*\bar{B}^*$
& $11279.61\sim11276.54$
& ---
& $3.98\sim1.42$
& $\checkmark$
& $\Omega_{bb}^{(\ast)}\pi/
\Omega_{bb}^{(\ast)}\rho/
\Xi_{bb}^{(\ast)}\bar{K}^{(\ast)}/
\Xi_b^{(\prime,\ast)}\bar{B}^{(\ast)}$ \\

\hline\hline

\end{tabular}%
}

\vspace{1mm}

\parbox{0.98\textwidth}{\footnotesize
Note: ``---'' denotes no solution or an unreported quantity.
The symbols $\checkmark$ and $\times$ indicate a retained candidate and no identified candidate, respectively, within the adopted model and parameter range. 
All pole classifications and quoted widths refer to the retained channel space.
For $J^P=5/2^-$, only the ${}^{6}S_{5/2}$ component is retained.
Bound-state radii are real within numerical accuracy; resonance radii are reported as $\operatorname{Re}r_{\mathrm{RMS}} +i\operatorname{Im}r_{\mathrm{RMS}}$ in fm and serve as structural indicators. 
A scale of $1~\mathrm{fm}$ is only a qualitative reference.}

\end{table*}

Within the OBE--GEM--CSM framework, we have investigated the near-threshold spectra of the hidden-bottom strange $\Xi_b^{(*,\prime)}B^{(*)}$ and double-bottom strange $\Xi_b^{(*,\prime)}\bar{B}^{(*)}$ systems. 
The predicted bound-state and resonance candidates within the cutoff range $\Lambda=800$--$1100$ MeV are summarized in Table~\ref{total}.

In the hidden-bottom sector, bound-state and resonance branches are obtained in the $I(J^P)=0(1/2^-)$ and $0(3/2^-)$ channels, together with two narrow resonances in the $1(3/2^-)$ channel. 
No candidate pole is found in the $1(1/2^-)$ channel. 
In the double-bottom sector, bound-state branches are obtained in the $I(J^P)=0(1/2^-)$, $1(1/2^-)$, and $1(3/2^-)$ channels, while two resonance branches are found in each of the $0(3/2^-)$ and $1(3/2^-)$ channels. 
For $J^P=5/2^-$, single-channel $S$-wave calculations yield isoscalar bound-state candidates in both systems and an additional isovector candidate in the double-bottom sector.

The formation of these states reflects the interplay of meson-exchange interactions, isospin factors, $G$-parity phases, and coupled-channel dynamics.
The $\sigma$ exchange generally provides intermediate-range attraction, while off-diagonal interactions and tensor forces enhance channel mixing. 
Spatially extended shallow bound states and relatively narrow near-threshold resonances are favored as molecular candidates, whereas compact solutions and states requiring larger cutoff values warrant greater caution. 
All pole classifications and calculated widths refer to the retained channel space.

For experimental searches, possible decay channels of the hidden-bottom strange candidates include $\eta_b(nS)\Lambda$, $\Upsilon(nS)\Lambda$,
$\eta_b(nS)\Sigma$, $\Upsilon(nS)\Sigma$, $B_s^{(*)}\Lambda_b$, $B_s^{(*)}\Sigma_b$, and $\Xi_b B^{(*)}$. 
The double-bottom candidates may be investigated in the $\Omega_{bb}^{(*)}\pi$,
$\Omega_{bb}^{(*)}\eta^{(\prime)}$,
$\Omega_{bb}^{(*)}\rho$,
$\Omega_{bb}^{(*)}\omega$,
$\Xi_{bb}^{(*)}\bar{K}^{(*)}$, and
$\Xi_b^{(\prime,*)}\bar{B}^{(*)}$ final states, where kinematically and quantum-mechanically allowed. 
These model-dependent predictions provide guidance for future experimental searches for strange pentaquark states in the bottom sector.

\acknowledgments
G.-H. L. is particularly grateful to Jun-chao Su for his invaluable guidance, generous assistance, and continued support throughout this work. 
He also sincerely thanks Qing-fu Song for insightful discussions and constructive suggestions that helped resolve the difficulties encountered during the research. 
This work was supported by the startup research funds of Henan University. 

\section*{Appendix}
This appendix collects the explicit spin structures and coordinate-space potentials used to construct the coupled-channel OBE interaction matrices.

\subsection{Spin structures}
The spin structures below use the hadron-channel ordering of the potential matrix. 
We begin with the diagonal term for channel 1 and its couplings to channels 2, 3, and 4.
\begin{equation}
\mathcal D_{11}
=
(\chi_3^\dagger\chi_1)
(\bm\epsilon_2\cdot\bm\epsilon_4^\dagger).
\label{eq:app-D11}
\end{equation}
\begin{equation}
\mathcal E_{12}
=
\sum_{m,n}
C_{\frac12 m,\,1n}^{\frac32,m+n}
\chi_{3,m}^\dagger
(\bm\epsilon_{3,n}^\dagger\cdot\bm\epsilon_2)
\chi_1 .
\label{eq:app-E12}
\end{equation}
\begin{equation}
\mathcal F_{12}
=
\sum_{m,n}
C_{\frac12 m,\,1n}^{\frac32,m+n}
\chi_{3,m}^\dagger
\mathcal S(
\hat{\bm r},
\bm\epsilon_{3,n}^\dagger,
\bm\epsilon_2)
\chi_1 .
\label{eq:app-F12}
\end{equation}
\begin{equation}
\mathcal E_{13}
=
\chi_3^\dagger\bm\sigma\cdot
(i\bm\epsilon_2\times\bm\epsilon_4^\dagger)\chi_1 .
\label{eq:app-E13}
\end{equation}
\begin{equation}
\mathcal F_{13}
=
\chi_3^\dagger
\mathcal S(
\hat{\bm r},
\bm\sigma,
i\bm\epsilon_2\times\bm\epsilon_4^\dagger)
\chi_1 .
\label{eq:app-F13}
\end{equation}
\begin{equation}
\mathcal E_{14}
=
\sum_{m,n}
C_{\frac12 m,\,1n}^{\frac32,m+n}
\chi_{3,m}^\dagger
(i\bm\epsilon_2\times\bm\epsilon_4^\dagger)
\cdot\bm\epsilon_{3,n}^\dagger
\chi_1 .
\label{eq:app-E14}
\end{equation}
\begin{equation}
\mathcal F_{14}
=
\sum_{m,n}
C_{\frac12 m,\,1n}^{\frac32,m+n}
\chi_{3,m}^\dagger
\mathcal S(
\hat{\bm r},
\bm\epsilon_{3,n}^\dagger,
i\bm\epsilon_2\times\bm\epsilon_4^\dagger)
\chi_1 .
\label{eq:app-F14}
\end{equation}

The next group gives the diagonal spin structure for channel 2 and its couplings to channels 3 and 4.
\begin{equation}
\mathcal D_{22}
=
\sum_{\substack{m,n\\a,b}}
C_{\frac12 a,\,1b}^{\frac32,a+b}
C_{\frac12 m,\,1n}^{\frac32,m+n}
(\chi_3^{a\dagger}\chi_1^m)
(\bm\epsilon_1^n\cdot\bm\epsilon_3^{b\dagger}) .
\label{eq:app-D22}
\end{equation}
\begin{equation}
\mathcal E_{23}
=
\sum_{m,n}
C_{\frac12 m,\,1n}^{\frac32,m+n}
\chi_3^\dagger\bm\epsilon_4^\dagger\cdot
(i\bm\sigma\times\bm\epsilon_1^n)
\chi_{1,m}.
\label{eq:app-E23}
\end{equation}
\begin{equation}
\mathcal F_{23}
=
\sum_{m,n}
C_{\frac12 m,\,1n}^{\frac32,m+n}
\chi_3^\dagger
\mathcal S(
\hat{\bm r},
\bm\epsilon_4^\dagger,
i\bm\sigma\times\bm\epsilon_1^n)
\chi_{1,m}.
\label{eq:app-F23}
\end{equation}
\begin{equation}
\mathcal E_{24}
=
\sum_{\substack{m,n\\a,b}}
C_{\frac12 a,\,1b}^{\frac32,a+b}
C_{\frac12 m,\,1n}^{\frac32,m+n}
\chi_3^{a\dagger}\chi_1^m\,
\bm\epsilon_4^\dagger\cdot
(i\bm\epsilon_1^n\times\bm\epsilon_3^{b\dagger}) .
\label{eq:app-E24}
\end{equation}
\begin{equation}
\mathcal F_{24}
=
\sum_{\substack{m,n\\a,b}}
C_{\frac12 a,\,1b}^{\frac32,a+b}
C_{\frac12 m,\,1n}^{\frac32,m+n}
\chi_3^{a\dagger}\chi_1^m\,
\mathcal S(
\hat{\bm r},
\bm\epsilon_4^\dagger,
i\bm\epsilon_1^n\times\bm\epsilon_3^{b\dagger}) .
\label{eq:app-F24}
\end{equation}

The remaining spin structures involve channels 3 and 4.
\begin{equation}
\mathcal D_{33}
=
(\chi_3^\dagger\chi_1)
(\bm\epsilon_2\cdot\bm\epsilon_4^\dagger).
\label{eq:app-D33}
\end{equation}
\begin{equation}
\mathcal E_{33}
=
\chi_3^\dagger\bm\sigma\cdot
(i\bm\epsilon_2\times\bm\epsilon_4^\dagger)\chi_1 .
\label{eq:app-E33}
\end{equation}
\begin{equation}
\mathcal F_{33}
=
\chi_3^\dagger
\mathcal S(
\hat{\bm r},
\bm\sigma,
i\bm\epsilon_2\times\bm\epsilon_4^\dagger)
\chi_1 .
\label{eq:app-F33}
\end{equation}
\begin{equation}
\begin{aligned}
\mathcal D_{34}
&=
\sum_{m,n}
C_{\frac12 m,\,1n}^{\frac32,m+n}
\chi_3^{m\dagger}
(\bm\sigma\cdot\bm\epsilon_3^{n\dagger})
(\bm\epsilon_2\cdot\bm\epsilon_4^\dagger)\chi_1.
\\
\end{aligned}
\label{eq:app-D34}
\end{equation}
\begin{equation}
\mathcal E_{34}
=
\sum_{m,n}
C_{\frac12 m,\,1n}^{\frac32,m+n}
\chi_3^{m\dagger}
(\bm\sigma\times\bm\epsilon_3^{n\dagger})
\cdot
(\bm\epsilon_2\times\bm\epsilon_4^\dagger)
\chi_1 .
\label{eq:app-E34}
\end{equation}
\begin{equation}
\mathcal F_{34}
=
\sum_{m,n}
C_{\frac12 m,\,1n}^{\frac32,m+n}
\chi_3^{m\dagger}
\mathcal S(
\hat{\bm r},
\bm\sigma\times\bm\epsilon_3^{n\dagger},
\bm\epsilon_2\times\bm\epsilon_4^\dagger)
\chi_1 .
\label{eq:app-F34}
\end{equation}
\begin{equation}
\mathcal D_{44}
=
\sum_{\substack{m,n\\a,b}}
C_{\frac12 a,\,1b}^{\frac32,a+b}
C_{\frac12 m,\,1n}^{\frac32,m+n}
\chi_3^{a\dagger}
(\bm\epsilon_1^n\cdot\bm\epsilon_3^{b\dagger})
(\bm\epsilon_2\cdot\bm\epsilon_4^\dagger)
\chi_1^m .
\label{eq:app-D44}
\end{equation}
\begin{equation}
\mathcal E_{44}
=
\sum_{\substack{m,n\\a,b}}
C_{\frac12 a,\,1b}^{\frac32,a+b}
C_{\frac12 m,\,1n}^{\frac32,m+n}
\chi_3^{a\dagger}
(\bm\epsilon_1^n\times\bm\epsilon_3^{b\dagger})
\cdot
(\bm\epsilon_2\times\bm\epsilon_4^\dagger)
\chi_1^m .
\label{eq:app-E44}
\end{equation}
\begin{equation}
\mathcal F_{44}
=
\sum_{\substack{m,n\\a,b}}
C_{\frac12 a,\,1b}^{\frac32,a+b}
C_{\frac12 m,\,1n}^{\frac32,m+n}
\chi_3^{a\dagger}
\mathcal S(
\hat{\bm r},
\bm\epsilon_1^n\times\bm\epsilon_3^{b\dagger},
\bm\epsilon_2\times\bm\epsilon_4^\dagger)
\chi_1^m .
\label{eq:app-F44}
\end{equation}

The tensor operator in these expressions is defined by
\begin{equation}
\mathcal S(\hat{\bm r},\bm a,\bm b)
=
3(\bm a\cdot\hat{\bm r})(\bm b\cdot\hat{\bm r})
-\bm a\cdot\bm b .
\label{eq:app-tensor-operator}
\end{equation}

\subsection{Coordinate-space potentials}

Using the spin structures above and the coupling combinations in Table~\ref{coupled}, we obtain the following coordinate-space matrix elements in the same channel order.
\begin{equation}
\begin{aligned}
\mathcal V^{11}
=&2\mathbb A\mathcal D_{11}Y(\Lambda,m_\sigma,r)
\\
&+\frac{\mathbb B}{4}
\left[
\mathcal G(I)\mathcal D_{11}Y(\Lambda,m_\rho,r)
-\mathcal D_{11}Y(\Lambda,m_\omega,r)
\right].
\label{eq:app-V11}
\end{aligned}
\end{equation}
\begin{equation}
\begin{aligned}
\mathcal V^{12}
={}&-\frac{\mathbb C}{6\sqrt2}
\Bigg\{
\mathcal G(I)
\left[
\mathcal E_{12}\nabla^2
+\mathcal F_{12}r\frac{\partial}{\partial r}
\frac1r\frac{\partial}{\partial r}
\right]Y(\Lambda_1,m_{\pi_1},r)
\\
&\qquad
-\left[
\mathcal E_{12}\nabla^2
+\mathcal F_{12}r\frac{\partial}{\partial r}
\frac1r\frac{\partial}{\partial r}
\right]Y(\Lambda_1,m_{\eta_1},r)
\Bigg\}
\\
&-\frac{\mathbb D}{3\sqrt2}
\Bigg\{
\mathcal G(I)
\left[
2\mathcal E_{12}\nabla^2
-\mathcal F_{12}r\frac{\partial}{\partial r}
\frac1r\frac{\partial}{\partial r}
\right]Y(\Lambda_1,m_{\rho_1},r)
\\
&\qquad
-\left[
2\mathcal E_{12}\nabla^2
-\mathcal F_{12}r\frac{\partial}{\partial r}
\frac1r\frac{\partial}{\partial r}
\right]Y(\Lambda_1,m_{\omega_1},r)
\Bigg\}.
\end{aligned}
\label{eq:app-V12}
\end{equation}
\begin{equation}
\begin{aligned}
\mathcal V^{13}
={}&-\frac{\mathbb C}{6\sqrt6}
\Bigg\{
\mathcal G(I)
\left[
\mathcal E_{13}\nabla^2
+\mathcal F_{13}r\frac{\partial}{\partial r}
\frac1r\frac{\partial}{\partial r}
\right]Y(\Lambda_2,m_{\pi_2},r)
\\
&\qquad
-\left[
\mathcal E_{13}\nabla^2
+\mathcal F_{13}r\frac{\partial}{\partial r}
\frac1r\frac{\partial}{\partial r}
\right]Y(\Lambda_2,m_{\eta_2},r)
\Bigg\}
\\
&-\frac{\mathbb D}{3\sqrt6}
\Bigg\{
\mathcal G(I)
\left[
2\mathcal E_{13}\nabla^2
-\mathcal F_{13}r\frac{\partial}{\partial r}
\frac1r\frac{\partial}{\partial r}
\right]Y(\Lambda_2,m_{\rho_2},r)
\\
&\qquad
-\left[
2\mathcal E_{13}\nabla^2
-\mathcal F_{13}r\frac{\partial}{\partial r}
\frac1r\frac{\partial}{\partial r}
\right]Y(\Lambda_2,m_{\omega_2},r)
\Bigg\}.
\end{aligned}
\label{eq:app-V13}
\end{equation}
\begin{equation}
\begin{aligned}
\mathcal V^{14}
={}&+\frac{\mathbb C}{6\sqrt2}
\Bigg\{
\mathcal G(I)
\left[
\mathcal E_{14}\nabla^2
+\mathcal F_{14}r\frac{\partial}{\partial r}
\frac1r\frac{\partial}{\partial r}
\right]Y(\Lambda_3,m_{\pi_3},r)
\\
&\qquad
-\left[
\mathcal E_{14}\nabla^2
+\mathcal F_{14}r\frac{\partial}{\partial r}
\frac1r\frac{\partial}{\partial r}
\right]Y(\Lambda_3,m_{\eta_3},r)
\Bigg\}
\\
&+\frac{\mathbb D}{3\sqrt2}
\Bigg\{
\mathcal G(I)
\left[
2\mathcal E_{14}\nabla^2
-\mathcal F_{14}r\frac{\partial}{\partial r}
\frac1r\frac{\partial}{\partial r}
\right]Y(\Lambda_3,m_{\rho_3},r)
\\
&\qquad
-\left[
2\mathcal E_{14}\nabla^2
-\mathcal F_{14}r\frac{\partial}{\partial r}
\frac1r\frac{\partial}{\partial r}
\right]Y(\Lambda_3,m_{\omega_3},r)
\Bigg\}.
\end{aligned}
\label{eq:app-V14}
\end{equation}
\begin{equation}
\begin{aligned}
\mathcal V^{22}
=&-\mathbb A'\mathcal D_{22}Y(\Lambda,m_\sigma,r)
\\
&-\frac{\mathbb B'}{8}
\left[
\mathcal G(I)\mathcal D_{22}Y(\Lambda,m_\rho,r)
-\mathcal D_{22}Y(\Lambda,m_\omega,r)
\right].
\label{eq:app-V22}
\end{aligned}
\end{equation}
\begin{equation}
\begin{aligned}
\mathcal V^{23}
={}&+\frac{\mathbb C'}{8\sqrt3}
\Bigg\{
\mathcal G(I)
\left[
\mathcal E_{23}\nabla^2
+\mathcal F_{23}r\frac{\partial}{\partial r}
\frac1r\frac{\partial}{\partial r}
\right]Y(\Lambda_4,m_{\pi_4},r)
\\
&\qquad
+\frac13
\left[
\mathcal E_{23}\nabla^2
+\mathcal F_{23}r\frac{\partial}{\partial r}
\frac1r\frac{\partial}{\partial r}
\right]Y(\Lambda_4,m_{\eta_4},r)
\Bigg\}
\\
&+\frac{\mathbb D'}{12\sqrt3}
\Bigg\{
\mathcal G(I)
\left[
2\mathcal E_{23}\nabla^2
-\mathcal F_{23}r\frac{\partial}{\partial r}
\frac1r\frac{\partial}{\partial r}
\right]Y(\Lambda_4,m_{\rho_4},r)
\\
&\qquad
-\left[
2\mathcal E_{23}\nabla^2
-\mathcal F_{23}r\frac{\partial}{\partial r}
\frac1r\frac{\partial}{\partial r}
\right]Y(\Lambda_4,m_{\omega_4},r)
\Bigg\}.
\end{aligned}
\label{eq:app-V23}
\end{equation}
\begin{equation}
\begin{aligned}
\mathcal V^{24}
={}&+\frac{\mathbb C'}{8}
\Bigg\{
\mathcal G(I)
\left[
\mathcal E_{24}\nabla^2
+\mathcal F_{24}r\frac{\partial}{\partial r}
\frac1r\frac{\partial}{\partial r}
\right]Y(\Lambda_5,m_{\pi_5},r)
\\
&\qquad
+\frac13
\left[
\mathcal E_{24}\nabla^2
+\mathcal F_{24}r\frac{\partial}{\partial r}
\frac1r\frac{\partial}{\partial r}
\right]Y(\Lambda_5,m_{\eta_5},r)
\Bigg\}
\\
&+\frac{\mathbb D'}{12}
\Bigg\{
\mathcal G(I)
\left[
2\mathcal E_{24}\nabla^2
-\mathcal F_{24}r\frac{\partial}{\partial r}
\frac1r\frac{\partial}{\partial r}
\right]Y(\Lambda_5,m_{\rho_5},r)
\\
&\qquad
-\left[
2\mathcal E_{24}\nabla^2
-\mathcal F_{24}r\frac{\partial}{\partial r}
\frac1r\frac{\partial}{\partial r}
\right]Y(\Lambda_5,m_{\omega_5},r)
\Bigg\}.
\end{aligned}
\label{eq:app-V24}
\end{equation}
\begin{equation}
\begin{aligned}
\mathcal V^{33}
={}&-\mathbb A'\mathcal D_{33}Y(\Lambda,m_\sigma,r)
\\
&-\frac{\mathbb B'}{8}
\left[
\mathcal G(I)\mathcal D_{33}Y(\Lambda,m_\rho,r)
-\mathcal D_{33}Y(\Lambda,m_\omega,r)
\right]
\\
&-\frac{\mathbb C'}{12}
\Bigg\{
\mathcal G(I)
\left[
\mathcal E_{33}\nabla^2
+\mathcal F_{33}r\frac{\partial}{\partial r}
\frac1r\frac{\partial}{\partial r}
\right]Y(\Lambda,m_\pi,r)
\\
&\qquad
+\frac13
\left[
\mathcal E_{33}\nabla^2
+\mathcal F_{33}r\frac{\partial}{\partial r}
\frac1r\frac{\partial}{\partial r}
\right]Y(\Lambda,m_\eta,r)
\Bigg\}
\\
&-\frac{\mathbb D'}{18}
\Bigg\{
\mathcal G(I)
\left[
2\mathcal E_{33}\nabla^2
-\mathcal F_{33}r\frac{\partial}{\partial r}
\frac1r\frac{\partial}{\partial r}
\right]Y(\Lambda,m_\rho,r)
\\
&\qquad
-\left[
2\mathcal E_{33}\nabla^2
-\mathcal F_{33}r\frac{\partial}{\partial r}
\frac1r\frac{\partial}{\partial r}
\right]Y(\Lambda,m_\omega,r)
\Bigg\}.
\end{aligned}
\label{eq:app-V33}
\end{equation}
\begin{equation}
\begin{aligned}
\mathcal V^{34}
={}&-\frac{\mathbb C'}{8\sqrt3}
\Bigg\{
\mathcal G(I)
\left[
\mathcal E_{34}\nabla^2
+\mathcal F_{34}r\frac{\partial}{\partial r}
\frac1r\frac{\partial}{\partial r}
\right]Y(\Lambda_6,m_{\pi_6},r)
\\
&\qquad
+\frac13
\left[
\mathcal E_{34}\nabla^2
+\mathcal F_{34}r\frac{\partial}{\partial r}
\frac1r\frac{\partial}{\partial r}
\right]Y(\Lambda_6,m_{\eta_6},r)
\Bigg\}
\\
&-\frac{\mathbb D'}{12\sqrt3}
\Bigg\{
\mathcal G(I)
\left[
2\mathcal E_{34}\nabla^2
-\mathcal F_{34}r\frac{\partial}{\partial r}
\frac1r\frac{\partial}{\partial r}
\right]Y(\Lambda_6,m_{\rho_6},r)
\\
&\qquad
-\left[
2\mathcal E_{34}\nabla^2
-\mathcal F_{34}r\frac{\partial}{\partial r}
\frac1r\frac{\partial}{\partial r}
\right]Y(\Lambda_6,m_{\omega_6},r)
\Bigg\}.
\end{aligned}
\label{eq:app-V34}
\end{equation}
\begin{equation}
\begin{aligned}
\mathcal V^{44}
={}&-\mathbb A'\mathcal D_{44}Y(\Lambda,m_\sigma,r)
\\
&-\frac{\mathbb B'}{8}
\left[
\mathcal G(I)\mathcal D_{44}Y(\Lambda,m_\rho,r)
-\mathcal D_{44}Y(\Lambda,m_\omega,r)
\right]
\\
&+\frac{\mathbb C'}{8}
\Bigg\{
\mathcal G(I)
\left[
\mathcal E_{44}\nabla^2
+\mathcal F_{44}r\frac{\partial}{\partial r}
\frac1r\frac{\partial}{\partial r}
\right]Y(\Lambda,m_\pi,r)
\\
&\qquad
+\frac13
\left[
\mathcal E_{44}\nabla^2
+\mathcal F_{44}r\frac{\partial}{\partial r}
\frac1r\frac{\partial}{\partial r}
\right]Y(\Lambda,m_\eta,r)
\Bigg\}
\\
&+\frac{\mathbb D'}{12}
\Bigg\{
\mathcal G(I)
\left[
2\mathcal E_{44}\nabla^2
-\mathcal F_{44}r\frac{\partial}{\partial r}
\frac1r\frac{\partial}{\partial r}
\right]Y(\Lambda,m_\rho,r)
\\
&\qquad
-\left[
2\mathcal E_{44}\nabla^2
-\mathcal F_{44}r\frac{\partial}{\partial r}
\frac1r\frac{\partial}{\partial r}
\right]Y(\Lambda,m_\omega,r)
\Bigg\}.
\end{aligned}
\label{eq:app-V44}
\end{equation}

\bibliographystyle{apsrev4-2}
\bibliography{BibTeX}  

\end{document}